\documentclass{aa}

\usepackage{subcaption}

\usepackage{graphicx}

\usepackage{txfonts}

\usepackage{natbib,twoopt}
\usepackage[colorlinks=true, linkcolor=blue, citecolor=blue, urlcolor=blue, breaklinks=true]{hyperref} 
\usepackage{orcidlink}

\usepackage{xcolor}

\usepackage{xcolor}
\newcommand{\commentbluethin}[1]{\textcolor{blue}}

\begin{document}

\title{Signatures of rotating magnetic flux tubes in the inner jet of M\,87}

\author{
    V.~A.~Makeev\inst{1}\thanks{e-mail: makeev.va.ph@gmail.com; Member of the International Max Planck Research School for Astronomy and Astrophysics at the Universities of Bonn and Cologne}\orcidlink{0009-0008-7830-4553}
    \and J.-S.~Kim\inst{1,2}\orcidlink{0009-0008-2431-6874}
    \and A.~P.~Lobanov\inst{1}\orcidlink{0000-0003-1622-1484}
}

\institute{
    Max-Planck-Institut für Radioastronomie, Auf dem Hügel 69, D-53121 Bonn, Germany
    \and
    Center for Astrophysics $|$ Harvard \& Smithsonian, 60 Garden Street, Cambridge, MA 02138, USA
}

\abstract{

    Investigations of structural evolution in the innermost regions of relativistic jets can provide insights into the connection between jet dynamics and the accretion flow. We analyze time-variable structures in the inner jet of M\,87 using 28 epochs of 43\,GHz VLBA observations from 2007--2008 reconstructed with Bayesian imaging software \texttt{resolve}. The analysis reveals two oscillating disturbances associated with variations of the apparent jet width and centerline position. These disturbances evolve with similar periods of approximately 390 days but accelerate differently, reaching apparent speeds of $\approx 0.66c$ and $\approx 2.6c$ at a 3\,mas distance from the core. These values are consistent with those previously identified for the slow and fast sheath components of the flow. We further identify two helically shaped emission patterns connecting the jet limbs. The slower pattern follows the evolution of the width disturbance, with the jet interior becoming systematically brighter near the apparent jet narrowing. The faster pattern propagates at $\approx 1.8c$ and shows evidence of a recurrence timescale of approximately 84 days. Both patterns lie close to the jet boundary, with their morphology indicative of opposite directions of rotation. We propose that the slow pattern traces a rotating magnetic flux tube anchored at $\approx 30\,r_\mathrm{g}$ in the accretion disk and potentially plasma-loaded through magnetic flux eruptions in a magnetically arrested disk, while the fast pattern may originate at $\approx3$--$6\,r_\mathrm{g}$ in the plunging region, where frame dragging reverses the rotation of the retrograde accretion flow. These findings suggest that the magnetic dynamics of the accretion flow can drive coherent disturbances and contribute to the observed velocity structure of relativistic jets.
    
}


\maketitle
\nolinenumbers

\section{Introduction} 
    
    Relativistic jets are thought to be launched and accelerated by large-scale magnetic fields threading the black hole and its accretion disk \citep{Blandford1977,Blandford1982,Lyubarsky2009} on characteristic energy dissipation scales extending up to $\sim 10^5$ gravitational radii. A number of recent numerical modelling studies show that the efficiency of jet collimation and acceleration on these scales is strongly affected by both the structure and evolution of the field itself and by the plasma loading along the magnetic field lines \citep[e.g.,][]{Liska2019,Ripperda2022,Oikawa2026}. Detailed matching these studies with observational evidence requires resolving and tracking the flow on sub-milliarcsecond angular scales, which can only be effectively achieved only for the nearest and powerful jets.
    
    The nearby radio galaxy M\,87 ($D = 16.7\,\mathrm{Mpc}$; \citealt{Mei2007}) hosts a supermassive black hole (SMBH) with a mass of $M_{\rm BH} = (6.6 \pm 0.7)\times10^9\,M_\odot$ \citep{Gebhardt2011} and a gravitational radius $r_\mathrm{g} = G\,M_\mathrm{BH}/c^2 \approx 65\,\mathrm{a.u.}$ (respective angular size $\theta_\mathrm{g}\approx 3.9\,\mu\mathrm{as}$), provides a unique opportunity to investigate these processes on scales of hundreds to thousands of gravitational radii. Internal structure and evolution of the inner jet in M\,87 have been probed extensively by very long baseline interferometry (VLBI) observations, revealing a limb-brightened, approximately parabolic jet, consistent with gradual magnetic collimation and acceleration \citep{Asada2012,Hada2013,Walker2018,Nakamura2018}.
    
    The innermost part of the jet exhibits complex structural and kinematic evolution. Analysis of the 43 GHz VLBA\footnote{Very Long Baseline Array of National Radio Astronomy Observatory, USA; \texttt{www.nrao.edu}} monitoring observations by \citet{Walker2008, Walker2016, Walker2018, Mertens2016} revealed two coexisting velocity components in the jet sheath: a slowly propagating component with apparent speeds of $\approx 0.4c$ and a faster, accelerating component reaching a speed of $\approx 2.3c$. The difference between the northern and southern limb velocities also provided evidence for jet rotation. Additional observations have revealed helical structures and transverse oscillations, including a wave with a characteristic period of approximately one year \citep{Nikonov2023,Ro2023,Ro2026}. Whether the two sheath speeds can be associated with distinct disturbances of the jet remains uncertain.

    Numerical simulations show that rotating, magnetized jets can develop helical and compressive disturbances \citep{Mizuno2012,Mizuno2014,Chatterjee2019,Nalewajko2026}. Radiative-transfer calculations further show that wound magnetic structures can appear as loops and arcs in the jet emission \citep{Tsunetoe2025,Tsunetoe2026}. The evolution of the emission between the limbs thus provides an additional way to examine the origin of changes in the jet outline. 

    This analysis benefits from recent developments of several novel approaches to imaging radio interferometry data employing regularized maximum likelihood \citep[RML;][]{Akiyama2019,Chael2019}, wavelet deconvolution \citep{Mueller2022,Mueller2023}, or Bayesian inference \citep{Arras2019,Tiede2026} which are capable of optimal image reconstruction \citep[see e.g.,][]{Arras2021,Lu2023,Kim2025}.
    
    In this work, we apply the Bayesian imaging software \texttt{resolve} \citep{Arras2019,Kim2024} for revisiting 28 epochs of the 2007--2008 VLBA observations at 43\,GHz \citep{Walker2008,Walker2016,Walker2018}. By separating variations in the apparent jet width from displacements of the centerline (the midpoint between the two limbs), we identify two disturbances propagating within 3\,mas of the core (Appendix~\ref{app:modelling}). Both exhibit periods of approximately 390\,days but accelerate differently downstream. Their apparent phase speeds are consistent with those of the slow and fast sheath components identified by \citet{Mertens2016}, suggesting that propagating patterns contribute to the observed velocity structure of the jet. We further identify two helical emission patterns connecting the jet limbs (Sect.~\ref{sec:bright_patterns}). The slow pattern follows the evolution of the width disturbance, while the fast pattern exhibits a shorter characteristic timescale of approximately 84\,days. We propose that these patterns may trace rotating magnetic flux tubes anchored at different locations in the accretion flow (Fig.~\ref{fig:jet_schematic}), linking the observed jet disturbances to the magnetic dynamics of the accretion flow.

\section{Results}
    \subsection{Bayesian imaging of the jet}
    
        We revisited 28 epochs of 43\,GHz Very Long Baseline Array (VLBA) observations of M\,87 from the 2007--2008 monitoring campaign, spanning approximately 1.2 years with a median cadence of 17 days \citep{Walker2018}. New images were reconstructed for all of these epochs using Bayesian self-calibration and imaging software \texttt{resolve} \citep{Arras2019, Kim2024}, which accounts for the position-dependent image resolution and provides uncertainty estimates. For each epoch, we obtained 40 posterior samples to quantify uncertainties in the reconstructed jet structure. Details of the data reduction and imaging, together with images of all epochs, are given in Appendix~\ref{app:observations_imaging}.

\begin{figure}
        \centering
        \includegraphics[width=1\linewidth]{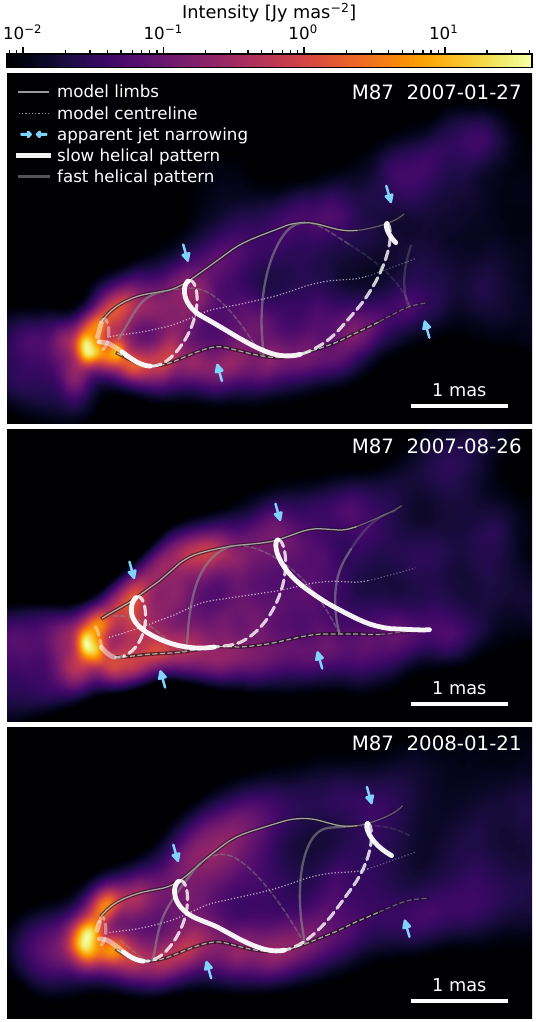}
        \caption{Reconstructed \texttt{resolve} posterior mean images of the M\,87 jet at selected epochs. The joint colour bar is shown above the first image; dates and days since the first epoch are given in each panel. White lines: fitted wave model (northern limb solid, southern limb dashed, centerline dotted).}
        \label{fig:BWgrid}
    \end{figure}

        The reconstructed images reveal substantial changes in the morphology of both jet limbs (Fig.~\ref{fig:BWgrid}), particularly in the inner jet, where the signal-to-noise ratio is highest. Similar variations are visible in the images of \citet{Walker2018}, although their limited image-plane resolution and the lack of uncertainty estimates prevented a more detailed quantitative analysis of the transverse jet structure. The Bayesian reconstructions allow us to examine its evolution more systematically.

    \subsection{Oscillations of the jet} 
        
\begin{figure*}
            \centering
            \begin{subfigure}{0.49\linewidth}
                \includegraphics[width=\linewidth]{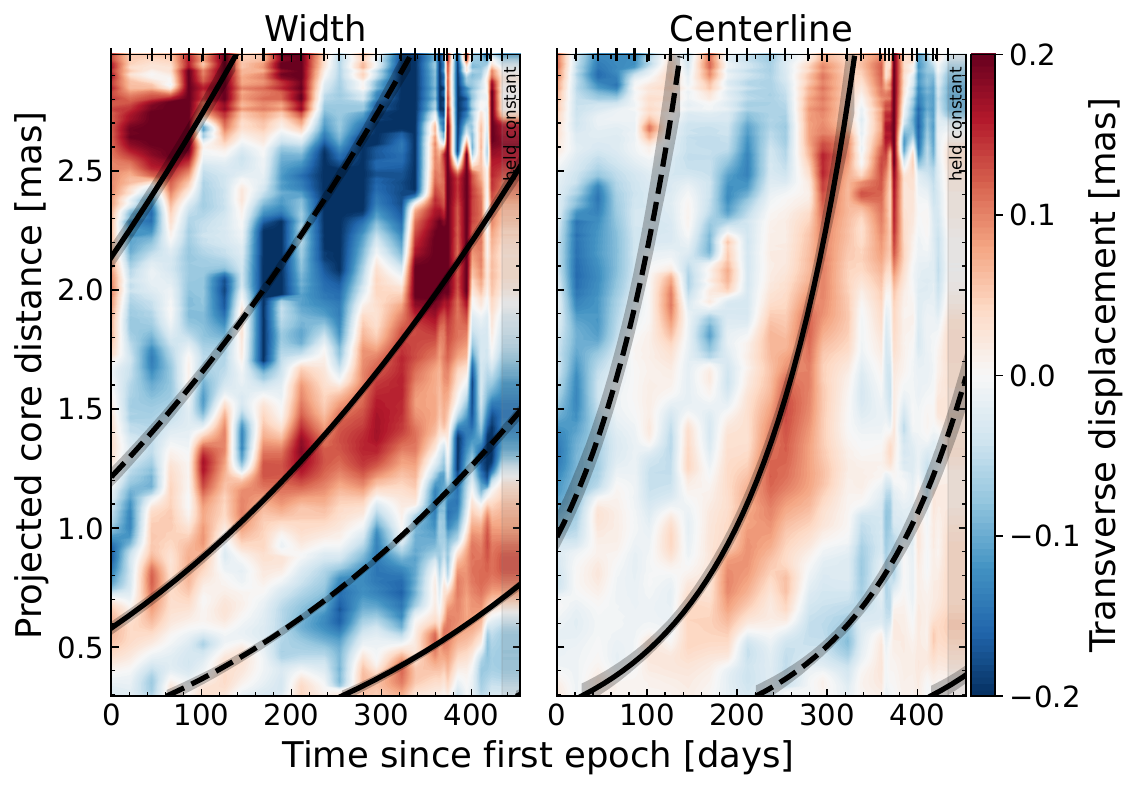}
                \caption{}\label{fig:displacement_map}
            \end{subfigure}\hfill
            \begin{subfigure}{0.49\linewidth}
                \includegraphics[width=\linewidth]{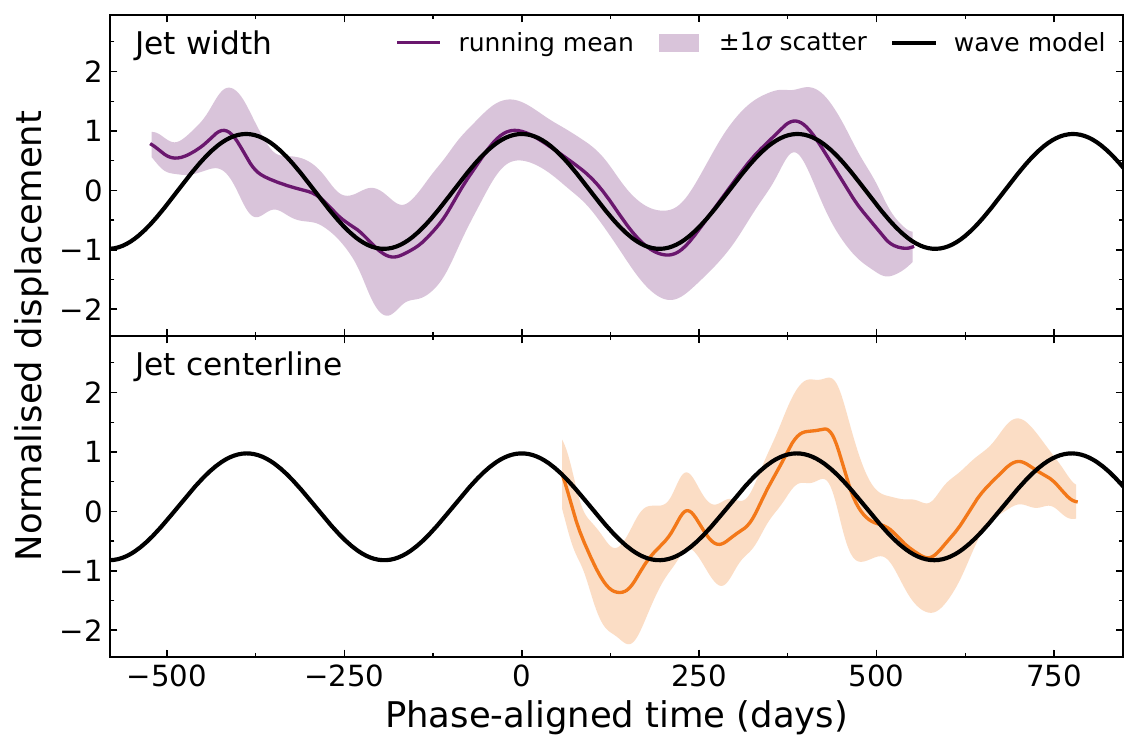}
                \caption{}\label{fig:phase_aligned}
            \end{subfigure}

            \caption{\small Width and centerline displacements over 0.29--3\,mas.(a)~Displacement versus time and distance; colours are interpolated between epochs (long top ticks), shaded bands mark gaps $>35$\,days, and the last epoch is held constant for 20\,d. Diagonal displacement stripes trace disturbances moving downstream. Black lines: maxima (solid) and minima (dashed) of the fitted waves, with 68\% bands. (b)~Displacements normalised by the local amplitude and shifted by the wave model phase delay, coloured by distance; black curves show the fitted waves.}    
            \label{fig:limbs_displ}
        \end{figure*}

        To describe the evolution of the jet shape and structure, for every observation we represent positions of the two brightened limbs with the apparent width (distance between two limbs), $W(r, t)=X_{\rm N}(r, t)-X_{\rm S}(r, t)$ and centerline, $C(r, t)=(X_{\rm N}(r, t)+X_{\rm S}(r, t))/2$ (the midpoint between two limbs) of the jet, where $X$ is the transverse offset of each limb. Both the width and centerline deviation amplitudes grow approximately as $r^{0.62\div0.72}$, different from the collimation profile of the jet $\propto r^{0.49\pm0.07}$ (Figs.~\ref{fig:jet_width_normalisation}a~and~\ref{fig:jet_width_normalisation}b, Appendix~\ref{app:wc_data}). Within 3\,mas of the core, their normalised deviations are well described by travelling waves with increasing local wavelengths, $\lambda\propto r^{\alpha}$ (see Appendix~\ref{app:modelling} for modelling details). Fig.~\ref{fig:displacement_map} compares the spatial and temporal changes of the jet width and centerline relative to the best-fit wave model. The fitted wave parameters, including period $P$, wavelength at 1\,mas $\lambda_0$ and corresponding apparent velocity $\beta_{\rm app} = \lambda/P\,\cdot {\rm mas}/c$ are summarised, in Table~\ref{tab:wave_parameters}. Both disturbances exhibit consistent periods of approximately 390\,d, but different wavelength evolution. The width disturbance shows moderate acceleration, consistent with the collimation profile of the jet, while the helical disturbance accelerates considerably faster. In the phase-aligned frame the data span 2.8 (width) and 1.9 (centerline) periods and follow the fitted waves well (Fig.~\ref{fig:phase_aligned}), supporting that periods are set by a coherent space-time pattern rather than by the one-year observing window. We note that beyond 3\,mas the behaviour becomes less clear due to the limited dynamic range.
        
        \begin{table}[htbp]
            \centering
            \renewcommand{\arraystretch}{1.2}
            \caption{Best-fit parameters of the width and centerline disturbances. The local wavelength is parametrised as $\lambda(r)=\lambda_0(r/1\,{\rm mas})^\alpha$. The apparent phase speeds are evaluated at 0.3 and 3\,mas, while $\phi_0$ denotes the phase at 1\,mas on 2007 January 27.}
            \label{tab:wave_parameters}
            \begin{tabular}{lcc}
        \hline
                \hline
                Parameter & Width & centerline \\
                \hline
                $P$ [d] & $388^{+12}_{-11}$ & $390^{+15}_{-13}$ \\
                $\lambda_0$ [mas] & $1.38 \pm 0.03$ & $3.00^{+0.19}_{-0.18}$ \\
                $\alpha$ & $0.59 \pm 0.07$ & $1.14 \pm 0.19$ \\
                $\beta_{\rm app}(0.3\,{\rm mas})$ & $0.168^{+0.018}_{-0.016}$ & $0.19^{+0.06}_{-0.04}$ \\
                $\beta_{\rm app}(3\,{\rm mas})$ & $0.66^{+0.05}_{-0.04}$ & $2.6^{+0.6}_{-0.5}$ \\
                $\phi_0$ [rad] & $2.25 \pm 0.16$ & $-3.09 \pm 0.16$ \\
                \hline
            \end{tabular}
        \end{table}
            
        The width-centerline description is also strongly favoured over fitting the two limbs separately (Appendix~\ref{app:limbs}). In the latter case, the limb displacement waves require different wavelengths. Since the limbs are the brightened edges of a single jet, this apparent loss of coherence is naturally explained by each limb reflecting both the width and centerline modes.

    \subsection{Bright patterns connecting the limbs}
    \label{sec:bright_patterns}
    
    The reconstructed images reveal bright bands crossing the jet interior (Fig.~\ref{fig:BWgrid}). On 2007 January 27, a band connects the limbs at a projected core distance of $r\approx1.1$\,mas. On 2007 August 26, a similar band appears at $r\approx0.5$\,mas (see Appendix~\ref{app:bridge}), together with a fainter one at $r\approx2.1$\,mas. On 2008 January 21, 359 days after the first epoch and close to one width-wave period later, the inner band is again visible at $r\approx1.0$\,mas. The bands propagate downstream at $\approx0.3$--$0.4\,c$, comparable to the width-wave speed at these distances (Table~\ref{tab:wave_parameters}).

    To test the coherence of this pattern across all 28 epochs, we fitted a rigidly rotating helix to the emission between the limbs (Appendix~\ref{app:helix_fit}). Based on the observed evolution, we adopted the period and wavelength of the width wave. The projection accounts for light-travel-time delays across the jet at a viewing angle of $17^\circ$. We fitted the helix radius and phase by maximising the signal-to-noise ratio along its projected trajectory. The best-fit helix passes through the observed bands and lies at $1.00$ ($0.95$--$1.20$) times the local jet radius (slow helical pattern in Fig.~\ref{fig:BWgrid}), rotating counter-clockwise in cross-section. Shuffling the observing epochs gives a chance probability of $p=5\times10^{-4}$.
    
    The brightness excess reveals a second, faster pattern between 2007 April and September (days 86--236; Appendix~\ref{app:fast_feature}). A bright feature, apparently connecting the limbs, propagates at $6.91\pm0.61$\,mas\,yr$^{-1}$ ($\beta_\mathrm{app}=1.82\pm0.16$) and reappears approximately 84 days later. Adopting this speed and assuming the 84 days period gives a helical wavelength of $1.59$\,mas. The model matches the emission across the eight epochs with $p=7\times10^{-4}$ (fast helical pattern in Fig.~\ref{fig:BWgrid}). As slow helix, fast one lies close to the jet boundary, but the data strongly favour its opposite rotation direction (clock-wise). The speed of the fast pattern is comparable to that of the centerline disturbance. We note that the evidence for periodicity is substantially weaker for the fast pattern, as it is clearly visible in fewer epochs than the slow pattern.

\section{Discussion}
\subsection{Two propagating disturbances and the velocity structure of M87}

Our analysis reveals two coherent disturbances with periods of $388^{+12}_{-11}$ and $390^{+15}_{-13}$ days, associated with variations of the jet width and centerline, respectively. Both disturbances accelerate downstream, but their wavelengths and phase velocities evolve differently (Fig.~\ref{fig:limbs_displ}). The width disturbance accelerates from $\beta_{\rm app}\simeq0.17$ to $0.66$ between 0.3 and 3 mas, while the helical wave accelerates from approximately $0.19$ to $2.6$. Consistent temporal periods suggest that both effects have the same physical driver.

Remarkably, estimated velocities correspond approximately to the two distinct velocity components identified by \citet{Mertens2016}) using wavelet-based image segmentation and evaluation (WISE) analysis \citep{Mertens2015, Mertens2016a} of the same 43 GHz monitoring campaign. As shown in Fig.~\ref{fig:beta_app_summ}, the width disturbance is consistent with the slowly propagating sheath component, while the centerline disturbance and fast pattern are consistent with the faster sheath component, which exhibits acceleration profile similar to the centerline disturbance, in agreement with the analytical estimates of \citet{Lyubarsky2009}. This suggests that the previously detected velocity stratification may, at least partly, reflect the coexistence of two different propagating patterns rather than exclusively distinct plasma flow velocities. Alternatively, the similarity of the centerline disturbance propagation speed and fast pattern to the fast sheath component might indicate advection with the plasma flow. 

\subsection{Connection to instabilities in the jet.}

\begin{figure}
        \centering
        \includegraphics[width=0.95\linewidth]{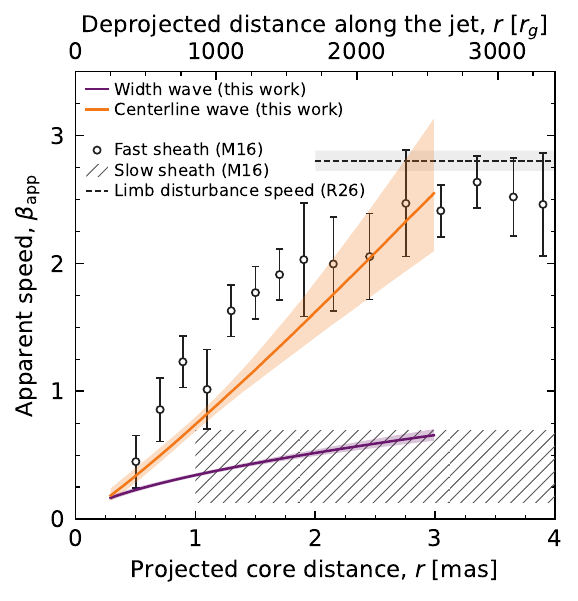}
        \caption{Comparison of the fitted apparent speeds of the width and ceterline distortions with previously reported apparent velocities in the M\,87 jet with measure phase velocity of the pattern. M16 corresponds to \citet{Mertens2016} and R26 to \citet{Ro2026}.}
        \label{fig:beta_app_summ}
    \end{figure}

Fig.~\ref{fig:beta_app_summ} also demonstrates that the apparent phase speed of the centerline wave approaches the values reported by \citet{Ro2023,Ro2026}. Using 22\,GHz KaVA monitoring observations from 2013--2016, these authors found that the two brightened limbs of the M\,87 jet oscillate nearly in phase, implying a coherent displacement of the jet centerline. \citet{Ro2026} measured apparent wave speeds of approximately $2.8c$ and wavelengths of $\sim9$--$10$\,mas, consistent with our centerline disturbance reaching $\beta_{\rm app}=2.6^{+0.6}_{-0.5}$ and $\lambda=10\pm2$\,mas at 3\,mas. Their period of $0.94\pm0.12$\,yr is close to our $~390$\,days estimate with both correspond to approximately annual variability. The agreement in propagation speeds, wavelengths, and characteristic timescales, despite the different observing epochs, suggests that the two studies may be tracing the same type of disturbance. 

In addition, \citet{Nikonov2023} identified several Kelvin--Helmholtz instability modes in high-sensitivity VLBI observations at 8 and 15\,GHz. Based on their analysis, the estimated local wavelength of the elliptical surface mode at a projected core separation of 3\,mas is approximately 13\,mas, consistent with our estimate for the jet centerline wave. Moreover, the corresponding wavelength of the interpreted elliptical body mode is approximately 6\,mas. The associated width perturbation could have a wavelength half as long, bringing it close to the width-wave wavelength measured in this work. These similarities suggest that the observed disturbances may be physically connected across spatial scales extending to hundreds of milliarcseconds.

If these oscillations are associated with a current-driven instability, as considered by \citet{Ro2026} or Kelvin-Helmholtz instability reported by \citet{Nikonov2023}, our observations suggests that the disturbance is already present at projected core separations as small as $\sim0.3$\,mas or $\sim260\,r_{\rm g}$ de-projected onto jet axis with viewing angle $\theta \sim 17^\circ$ \citep{Mertens2016}, substantially closer to the jet base than previously established.

\subsection{A rotating magnetic flux tube}

\begin{figure*}
    \centering
    \begin{minipage}[c]{0.72\textwidth}
        \centering
        \includegraphics[width=\linewidth]{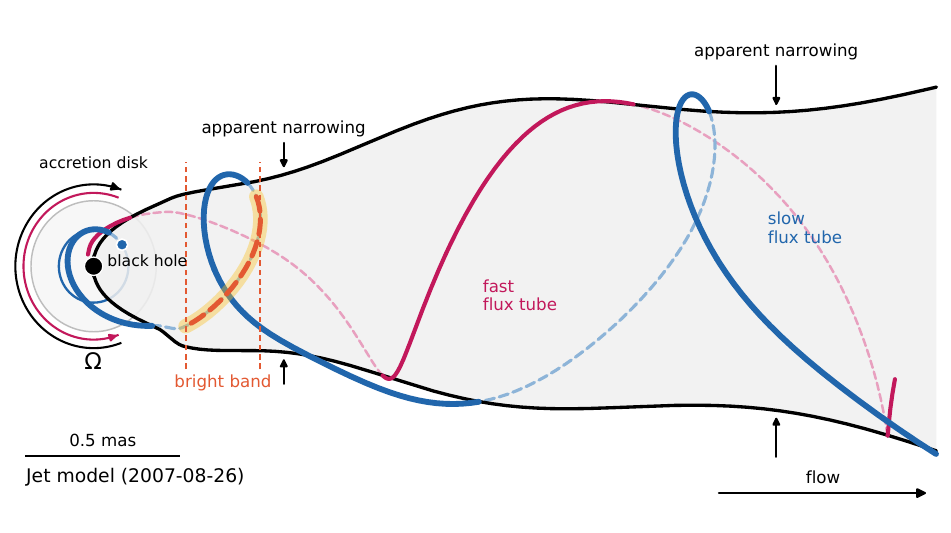}
    \end{minipage}
    \hfill
    \begin{minipage}[c]{0.27\textwidth}
        \caption{Schematic of the inner jet on 2007 August 26 (sky projection, north up). The jet boundaries are defined by the fitted width and centerline waves (Table~\ref{tab:wave_parameters}; Appendix~\ref{app:wave_model}). Blue and magenta curves represent the slow and fast magnetic flux tubes rotating in opposite directions. The slow tube follows the wavelength of the width disturbance, while the fast tube has a wavelength of 1.59\,mas. The yellow-orange segment marks the observed flux bridge. Both helices are projected assuming a viewing angle of $\theta=17^\circ$ \citep{Mertens2016}, accounting for light-travel-time effects.}
        \label{fig:jet_schematic}
    \end{minipage}
\end{figure*}

    The simultaneous presence of apparent jet width and centerline distortions with nearly identical periods suggests a common driving mechanism. We propose that both signatures may originate from a rotating magnetic flux tube anchored to the accretion disk, as illustrated schematically in Fig.~\ref{fig:jet_schematic}. A wound magnetic structure embedded in the jet outline could produce an apparent periodic transverse displacement of the emission pattern together with an apparent modulation of the jet width as different parts of the structure rotate into the line of sight.

    The evidence of helically-wound brightened pattern inside the jet, moving with the apparent jet narrowing, is consistent with flux arcs naturally produced by helical magnetic field line bundles (magnetic flux tubes) in GRMHD radiative-transfer simulations \citep{Tsunetoe2025,Tsunetoe2026}. In our schematic (Fig.~\ref{fig:jet_schematic}), the bridge corresponds to the segment near the first loop of the projected rotating flux tube.

    Associating the observed period $\sim388$-day period of the apparent jet-width oscillation and brightened helical pattern with the rotation of a magnetic flux tube provides a constraint on its anchoring location. A flux tube threading the black hole horizon and rotating with this period would require a dimensionless black hole spin of $a_*\sim0.05$, assuming $\Omega_F\simeq\Omega_H/2$ \citep{Blandford1977,Tchekhovskoy2008}. Such a low spin is disfavored by jet-power constraints and EHT-based GRMHD modelling of M\,87$^*$ \citep[$a_*\sim0.9$;][]{EventHorizonTelescope2019,EventHorizonTelescope2025}, suggesting an origin in the accretion disk. Assuming Keplerian rotation at the footpoint gives a characteristic anchoring radius of $R_{\rm K}\sim30\,r_g$ on the accretion disk. However, MAD simulations reveal substantially sub-Keplerian rotation of the accretion flow and individual magnetic flux bundles \citep{McKinney2012,Porth2021}, making this radius an upper limit. The fitted counter-clockwise rotation for the helical pattern in this flux-tube model is also consistent with retrograde rotation of the accretion disk supported by jet kinematics \citep{Mertens2016,Walker2018}, nuclear gas disk observations \citep{Harms1994,Walsh2013}, and compatible with the interpretation of the EHT horizon-scale observations \citep{EventHorizonTelescope2019}. 

    If the fast helical pattern also traces a rotating magnetic flux tube, its preferred rotation direction suggests a different anchoring region. In a retrograde accretion flow, relativistic frame dragging forces the plunging gas to reverse its rotation and eventually corotate with the black hole \citep{Bardeen1972}. Near this transition, the gas rotates slowly despite its proximity to the horizon. For a black hole spin of $a_*\simeq0.9$, the observed period of $\sim84$ days can be reproduced at $r\simeq2.3$--$2.6\,r_g$ in the plunging region of a retrograde accretion flow (Appendix~\ref{app:fast_footpoint}). In comparison, a magnetic flux tube threading the horizon would rotate with a characteristic period of only $\sim15$ days for $\Omega_F\simeq\Omega_H/2$. The fast pattern could therefore originate in the plunging region of the retrograde accretion flow (Fig.~\ref{fig:jet_schematic}). This interpretation remains tentative, as the observations cover fewer than two rotation cycles and the dynamics of the plunging flow may be substantially modified by magnetic stresses. Strong differential rotation in this region could also limit the lifetime of such a structure.

    Within the flux tube interpretation for the slow disturbance, its intrinsic phase speed and the width-oscillation period imply $|B_z/B_\phi|\simeq1.00$--$1.08$ at a projected core separation of $\sim0.5$\,mas (Eq.~\ref{eq:magnetic_field_ratio}). The axial and toroidal field components are thus comparable, giving a magnetic pitch angle of $\psi_B\simeq43^\circ$--$45^\circ$ measured from the jet axis. At the same period and local radius, the adopted force-free reference gives $|B_z/B_\phi|_{\rm ff}\simeq2.32$ and $\psi_{B,\rm ff}\simeq23^\circ$ (Eq.~\ref{eq:magnetic_field_ratio_ff}). The inferred field is therefore more tightly wound than in this reference configuration.
    
    Using the adopted three-dimensional location of the arc, we estimate the disk footpoint radius by tracing the corresponding flux surface inward, assuming that the flux tube follows the measured jet collimation profile (Fig.~\ref{fig:width_profile}). Extrapolating the approximate force-free flux surface with $\nu\simeq0.89$ to the disk gives $R_0\sim6\,r_{\rm g}$. If this radius is adopted and the tube corotates with its footpoint, the observed period implies a rotation rate of about $10\%$ of the local Keplerian rate. The inferred radius is sensitive to the inward extrapolation of the collimation profile. At 86\,GHz, the measured jet radius flattens to $R_{\rm j}\sim35\,r_{\rm g}$ within a projected core separation of $\sim0.2$\,mas \citep[half of the measured jet width;][]{Lu2023}, indicating a change in the near-core collimation profile.

    A possible origin for such disk-connected structures is provided by magnetic flux eruptions in magnetically arrested disks (MADs). This phenomenon was used to explain the nature of the near-infrared flares observed in Sgr~A* \citep{Gravity2018, GRAVITY2020, Gravity2023}. In MAD simulations magnetic flux eruptions and reconnection produce strongly magnetized, vertically oriented flux tubes threading the accretion disk \citep{Ripperda2022,Antonopoulou2025,Loules2026}. These structures can orbit at radii of approximately $5$--$40\,r_g$ and extend into the region surrounding the jet \citep{Porth2021}. Recent GRMHD simulations further demonstrate that such magnetic structures can influence the morphology of the M\,87 jet \citep{Glaser2026}, while magnetic flux eruptions can produce pronounced helical distortions of the jet sheath \citep{Nalewajko2026}. These findings provide a physical motivation for the rotating flux-tube configuration illustrated in Fig.~\ref{fig:jet_schematic}.
    
    The approximately annual transverse oscillations reported by \citet{Ro2023,Ro2026} further support a persistent or recurrent driving mechanism, although differences in wavelengths and observing epochs prevent direct identification with our disturbances. The different propagation speeds and spatial phases of the width and centerline waves also indicate that a simple rigidly rotating structure is insufficient to describe their evolution. A rotating flux tube instead provides a common origin for the observed distortions and brightness enhancements.

\section{Conclusions}
    
    Using Bayesian reconstructions of the 2007--2008 VLBA observations at 43\,GHz, we identify two coherent propagating disturbances in the inner M\,87 jet, associated with variations of its width and centerline. Both exhibit periods of approximately 390\,days but distinct acceleration profiles, reaching apparent speeds of $0.66c$ and $2.6c$ at 3\,mas, respectively. Their close correspondence with the previously identified slow and fast sheath components \citep{Mertens2016} suggests that the observed velocity stratification may partly reflect distinct propagating patterns rather than exclusively plasma flow velocities.

    We further identify two helically shaped brightness patterns propagating downstream within the jet, with distinct characteristic periods, apparent speeds, and opposite senses of rotation. The slower pattern follows the evolution of the width disturbance, while the propagation speed of the faster pattern is comparable to that of the centerline disturbance. The systematic enhancement of emission in the jet interior near the narrowest phases of the width wave further supports a physical connection between the brightness patterns and the oscillations of the jet outline
    
    We propose that these signatures share a common origin in rotating magnetic flux tubes anchored to the accretion disk, potentially formed through magnetic flux eruptions in a magnetically arrested disk (MAD). Based on the observed period, we estimate a magnetic flux tube to be anchored to the accretion disk at a footpoint radius of $\lesssim30\,r_g$, with the Keplerian estimate providing an upper limit due to potentially sub-Keplerian rotation. The emission excess geometry is also consistent with counter-clockwise rotation within the proposed configuration. Together, these findings provide potential observational evidence for a disk-connected driver of MHD disturbances and instabilities in the jet, linking the magnetic dynamics of the accretion flow to the observed velocity structure and emission morphology on much larger scales.

\begin{acknowledgement}
We thank Eduardo Ros and Christian Fendt for helpful comments and discussions. We additionally thank Craig Walker for making their data public.  

This research was funded by the European Union (ERC MuSES project No 101142396). Views and opinions expressed are however those of the author(s) only and do not necessarily reflect those of the European Union or the European Research Council. Neither the European Union nor the granting authority can be held responsible for them.
Support for J.K. was provided by the NSF through grants AST-1935980, AST-2034306, and AST-2535855; and by the Gordon and Betty Moore Foundation through grants GBMF5278 and GBMF10423.  This work was supported in part by the Black Hole Initiative at Harvard University, which is funded by the John Templeton Foundation (grants 60477, 61479, and 62286) and the Gordon and Betty Moore Foundation (grant GBMF8273).

This work began as part of VAM's master's thesis, which was defended at the University of Bonn in August 2025.

The authors used AI tools to improve the grammar and clarity of the manuscript. The authors reviewed the edits and take responsibility for the final text.
\end{acknowledgement}

\bibliography{bibM87}{}
\bibliographystyle{aa}

\begin{appendix}

\section{Observational data reduction and Bayesian imaging}
    \label{app:observations_imaging}

    Table~\ref{tab:observations} provides a complete list of the 43~GHz VLBA observations included in the analysis. For each epochs we perform a priori calibration of the correlated data using CASA-based automated pipeline \texttt{rPICARD} \citep{Janssen2019} (with an exception for one epoch, marked in Table~\ref{tab:observations}). We averaged the calibrated visibilities over 10~s time intervals and over intermediate frequencies intervals before imaging. 
    
    We performed Bayesian self-calibration and imaging using  \texttt{resolve} software \citep{Arras2019, Arras2021, Kim2024, Junklewitz2016}. For each epoch, we reconstructed the image in the domain of \(2048 \times 1024\) pixels over a field of view of \(30 \times 15~\mathrm{mas}^{2}\). This corresponds to a pixel size of approximately $\Delta x_{\rm px} = 0.0146~\mathrm{mas}$. 
    We note, that the effective angular resolution is determined by the interferometric data rather than by the numerical pixel size, but consistent with it. For each epoch we use 40 posterior samples for each Metric Gaussian Variational Inference \citep[MGVI][]{knollmuller2019} reconstruction that provides uncertainty estimation of reconstructed parameters, such as image and gain solutions. The adopted reconstruction hyperparameters are listed in Table~\ref{tab:resolve_hyperparameters}.
    
\begin{table*}[htbp]
    \centering
    \caption{VLBA observations used in the analysis.}
    \label{tab:observations}
        \begin{tabular}{lllll}
        \hline
        \hline
        Project code & Observation date && Project code & Observation date \\
        \hline
        BW088A & 2007 January 27 && BW088P & 2007 November 17 \\
        BW088B & 2007 February 17 && BW088R & 2007 December 15 \\
        BW088C & 2007 March 13 && BW088S & 2007 December 30 \\
        BW088D & 2007 April 3 && BW088T$^\dagger$ & 2008 January 21 \\
        BW088E & 2007 April 23 && BW090A & 2008 January 26 \\
        BW088F & 2007 May 9 && BW090B & 2008 January 31 \\
        BW088G & 2007 June 2 && BW090C & 2008 February 4 \\
        BW088H & 2007 June 21 && BW090E & 2008 February 15 \\
        BW088I & 2007 July 15 && BW090G & 2008 February 25 \\
        BW088J & 2007 August 4 && BW090H & 2008 March 2 \\
        BW088K & 2007 August 26 && BW090J & 2008 March 12 \\
        BW088L & 2007 September 20 && BW090K & 2008 March 19 \\
        BW088M & 2007 October 7 && BW090L & 2008 March 24 \\
        BW088O & 2007 November 2 && BW090N & 2008 April 5 \\
        \hline
        \end{tabular}
    \par\smallskip
    {\footnotesize $^\dagger$\,Original calibration by \citet{Walker2016} using AIPS instead of \texttt{rPICARD} .}
\end{table*}

\begin{figure*}
        \centering
        \begin{subfigure}[t]{0.48\textwidth}
            \centering
            \includegraphics[width=\linewidth]{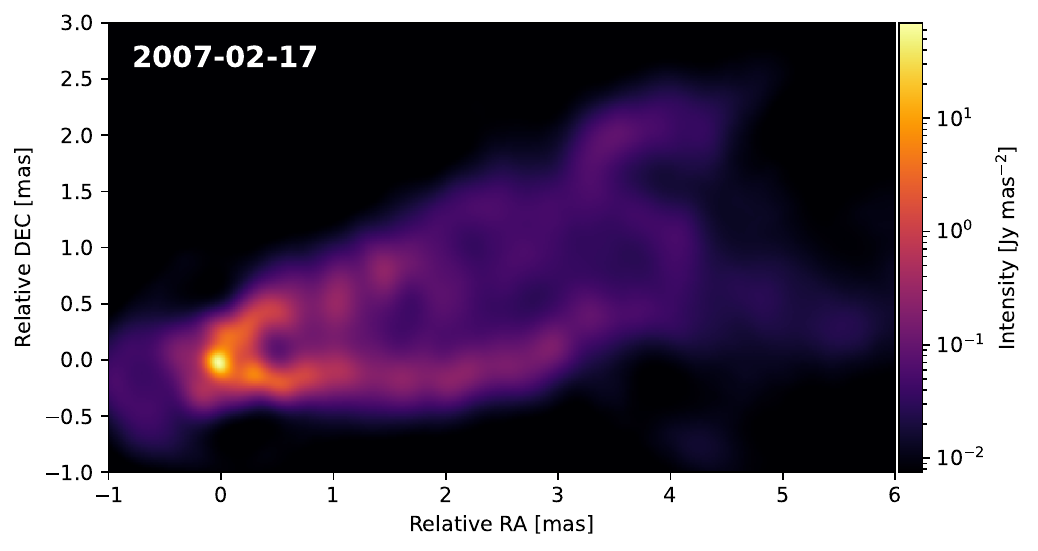}
            \caption{Posterior-averaged image reconstruction.}
            \label{fig:BW088B_image}
        \end{subfigure}
        \hfill
        \begin{subfigure}[t]{0.48\textwidth}
            \centering
            \includegraphics[width=\linewidth]{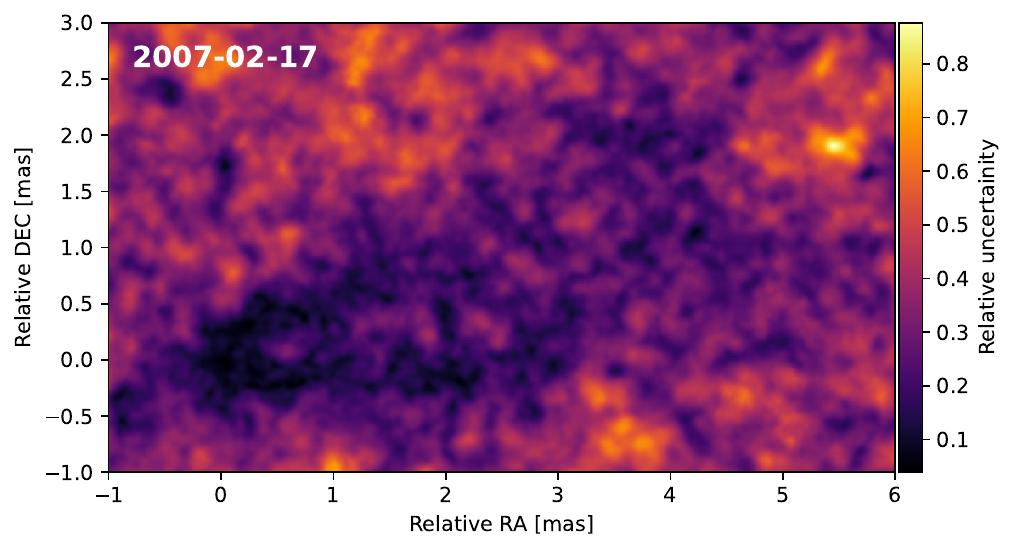}
            \caption{Relative uncertainty of the reconstructed intensity.}
            \label{fig:BW088B_error}
        \end{subfigure}
    
        \vfill
    
        \begin{subfigure}[t]{0.48\textwidth}
            \centering
            \includegraphics[width=0.95\linewidth]{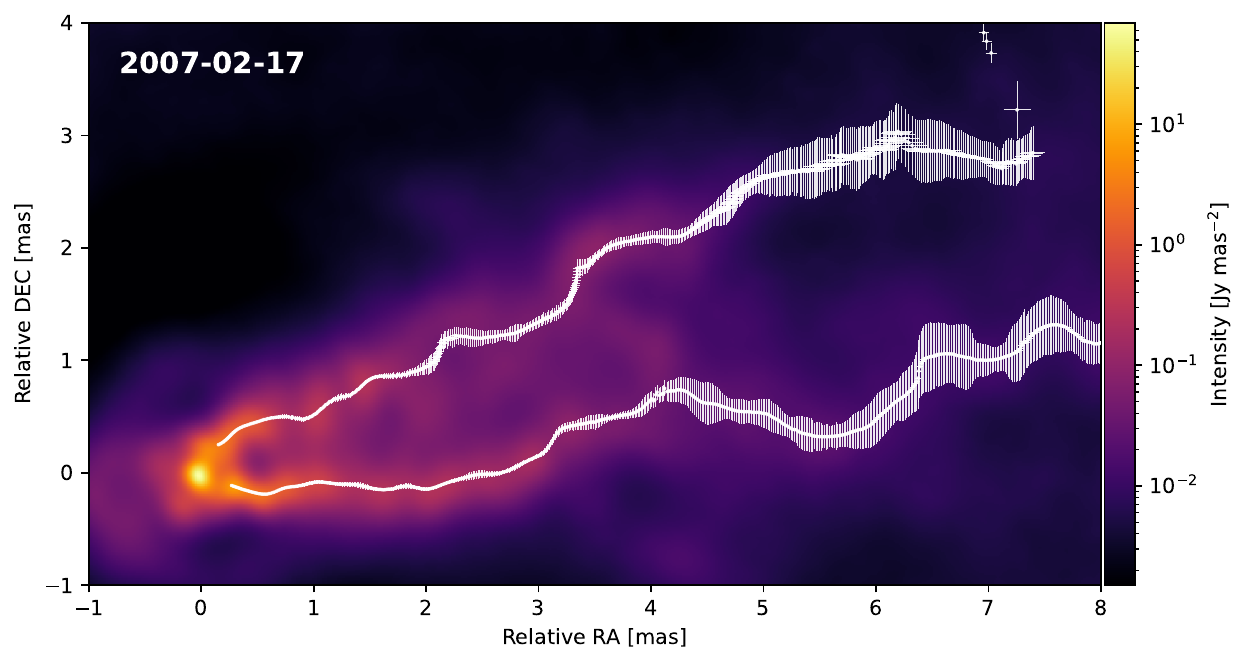}
            \caption{Reconstructed image with fitted limb ridgelines and their positional uncertainties.}
            \label{fig:BW088B_rline}
        \end{subfigure}
    
        \caption{Bayesian reconstruction of the M\,87 jet on 2007 February 17, showing the reconstructed brightness distribution, its uncertainty, and the extracted jet limb ridgelines.}
        \label{fig:BW088B_comparison}
    \end{figure*}

\begin{figure*}
    \centering
    \includegraphics[width=0.95\linewidth]{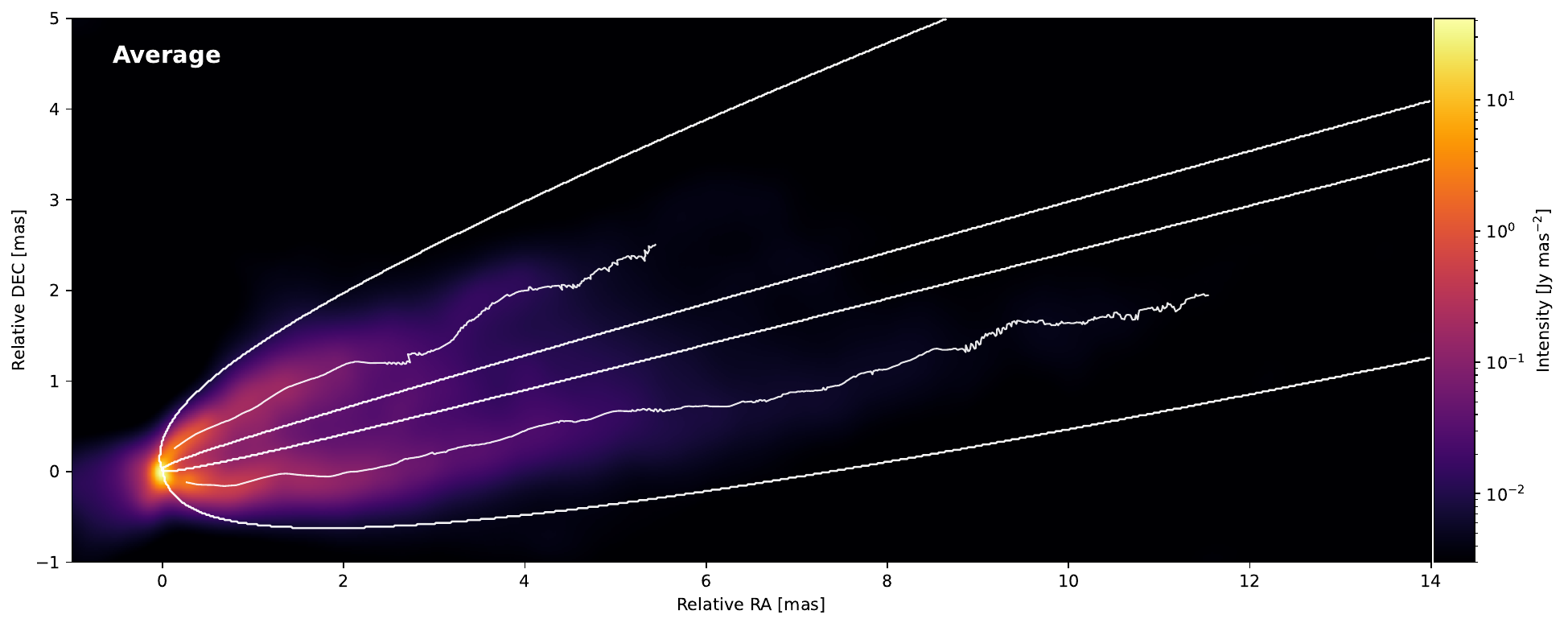}
    \caption{Time-averaged image of the M\,87 jet showing the regions used to identify the northern and southern limbs and their mean ridgelines.}
    \label{fig:average_image}
\end{figure*}

\begin{figure*}
    \centering
    \includegraphics[width=1\linewidth]{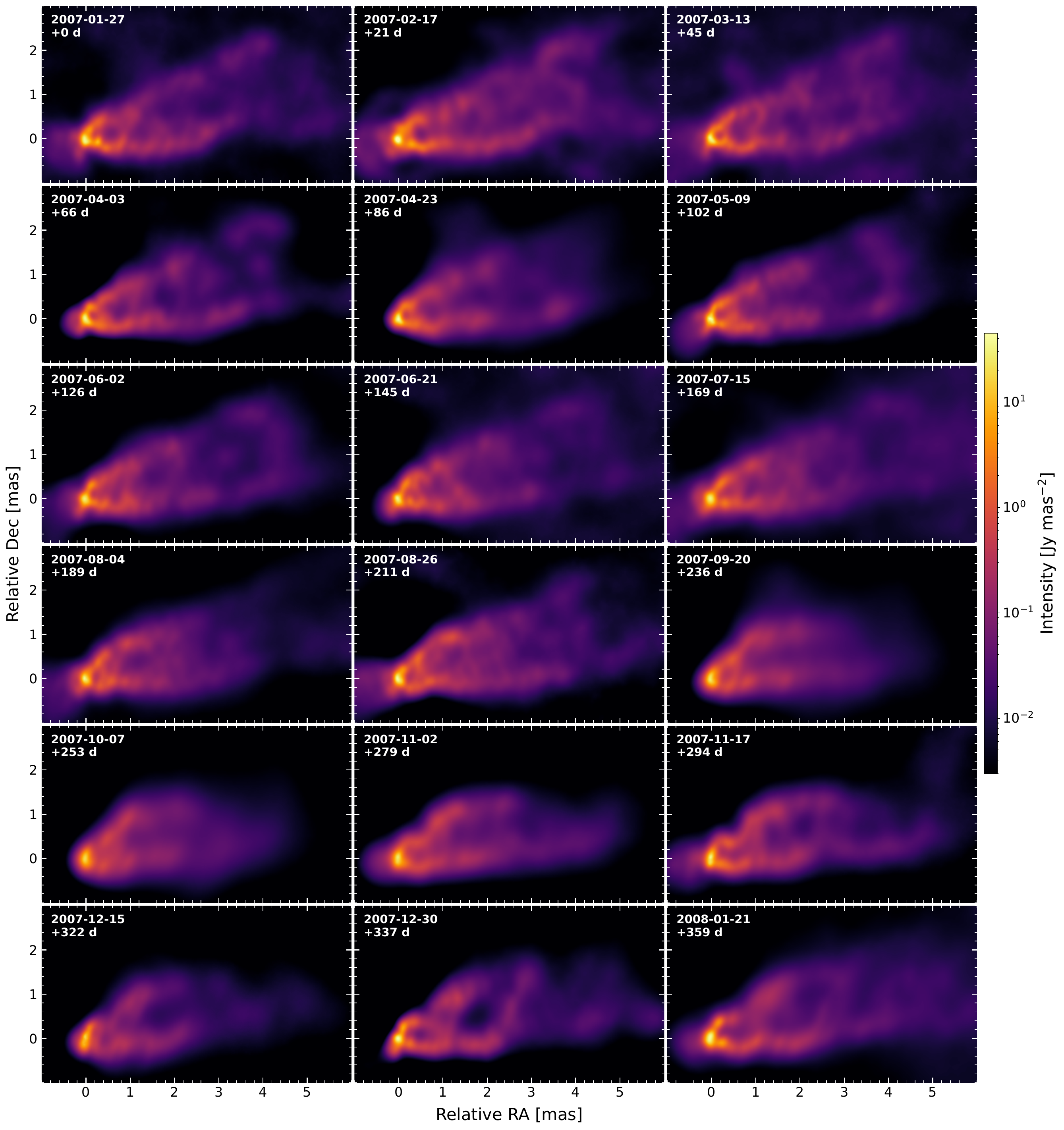}
    \caption{Posterior-mean images of the M\,87 jet reconstructed from 18 epochs of 43 GHz VLBA observations BW088 used in this study. A common color scale is shown on the right. The observation date and the number of days elapsed since the first observation are indicated in the left top corner of each panel.}
    \label{fig:grid_all1}
\end{figure*}

\begin{figure*}
    \centering
    \includegraphics[width=1\linewidth]{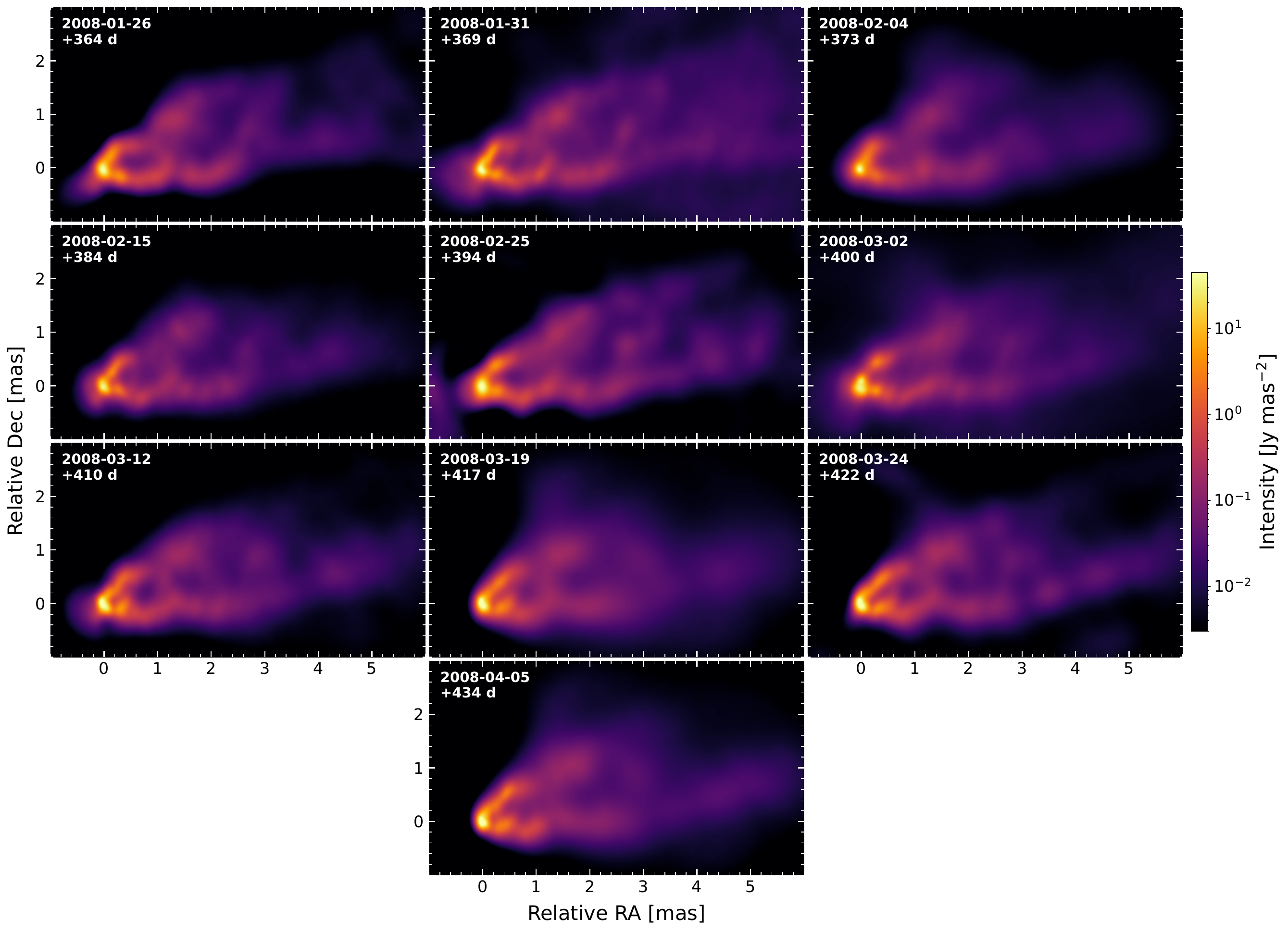}
    \caption{Posterior-mean images of the M\,87 jet reconstructed from 10 epochs of 43 GHz VLBA observations BW090 used in this study. A common color scale is shown on the right. The observation date and the number of days elapsed since the first observation are indicated in the left top corner of each panel.}
    \label{fig:grid_all2}
\end{figure*}

    \begin{table*}[htbp]
    \centering
    \caption{Hyperparameters of the sky-brightness distribution and of the antenna-based phase and amplitude
    correction models. Ranges are given where the values for some runs differ; all other values are identical for all files. A dash indicates that the corresponding parameter is not used.}
    \label{tab:resolve_hyperparameters}
    \begin{tabular}{lcccccc}
        \hline
        \hline
        & \multicolumn{2}{c}{Sky distribution}
        & \multicolumn{2}{c}{Phase}
        & \multicolumn{2}{c}{Amplitude} \\
        \cline{2-7}
        Parameter
        & Mean & Std.
        & Mean & Std.
        & Mean & Std. \\
        \hline
        Offset             & 27.0--35.0 & --        & 0.0  & --  & 0.0  & --   \\
        Zero-mode variance & 0.3--1.0   & 0.1--0.5  & 0.3  & 0.2 & 0.1  & 0.05 \\
        Fluctuations       & 3.0        & 1.5       & 0.5  & 0.3 & 0.1  & 0.05 \\
        Flexibility        & 1.0        & 0.5       & 0.5  & 0.2 & 0.5  & 0.2  \\
        Asperity           & --         & --        & --   & --  & --   & --   \\
        Average slope      & -2.0       & 0.5       & -2.5 & 0.3 & -3.0 & 0.3  \\
        \hline
    \end{tabular}
\end{table*}
    We used Gaussian process prior with correlation kernels for sky and gain calibration models. For the sky model, we utilized log-normal Gaussian process prior. To account for residual calibration uncertainties and other unmodelled systematic effects, we add an amplitude-dependent term to the thermal-noise variance:
   $
        \sigma_{\mathrm{tot}}^{2}
        =
        \sigma_{\mathrm{thermal}}^{2}
        +
        \sigma_{\mathrm{sys}}^{2},
        \label{eq:total_uncertainty}
    $
    where
    $
        \sigma_{\mathrm{sys}}
        =
        0.03\,| A|,
        \label{eq:systematic_uncertainty}
    $
    and \(A\) is the measured visibility amplitude. Example of the average of the reconstructed MGVI samples for one epoch as well as relative uncertainty are shown in Figs.~\ref{fig:BW088B_image},\ref{fig:BW088B_error}. An average image across all 28 epochs is shown in Fig.~\ref{fig:average_image}, demonstrating reconstructed emission up to 12\,mas from the bright core. All reconstructed posterior-average images for all epochs are shown in Figs.~\ref{fig:grid_all1}--\ref{fig:grid_all2}.
    
\section{Modelling of the jet-edge oscillations}
\label{app:modelling}

\subsection{Extracting positions of the limbs}
\label{app:ridgelines}

To separate the northern and southern limbs, we manually define conservative masks on the campaign-averaged image (Fig.~\ref{fig:average_image}), which remain fixed for all epochs. Pixels outside each mask are set to zero before tracing the limb ridgelines. For each epoch, we sample the reconstructed brightness along circular arcs centred on the core, with radii ranging from 0.29 to 11.7\,mas in steps of one pixel (0.0146\,mas). On each arc, the limb position is determined as the brightness-weighted circular mean of the position angles of pixels brighter than the arc median. The ridgelines are traced on the the posterior mean image of each epoch, and the same procedure is repeated for all 40 MGVI posterior samples. The uncertainties in position angle, sky coordinates, and brightness are estimated from the standard deviations across these samples. An example of the extracted ridgelines is shown in Fig.~\ref{fig:BW088B_rline}, while Fig.~\ref{fig:average_image} shows the ridgelines and used masked of the time-averaged image.

\subsection{Width and centerline}
\label{app:wc_data}

\begin{figure*}
    \centering
    \begin{subfigure}[t]{0.49\linewidth}
        \centering
        \includegraphics[width=\linewidth]{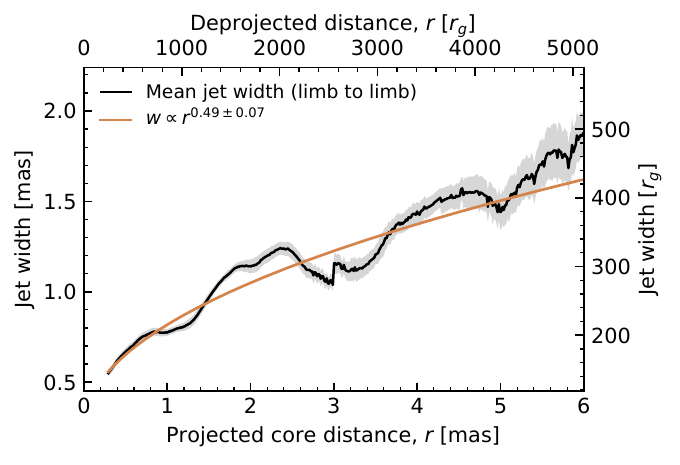}
        \caption{Width of the time-averaged jet, $2R_{\rm jet}$, with the propagated uncertainty of the mean (dark band),
        the epoch-to-epoch spread (light band) and a power-law fit.}
        \label{fig:width_profile}
    \end{subfigure}
    \hfill
    \begin{subfigure}[t]{0.49\linewidth}
        \centering
        \includegraphics[width=\linewidth]{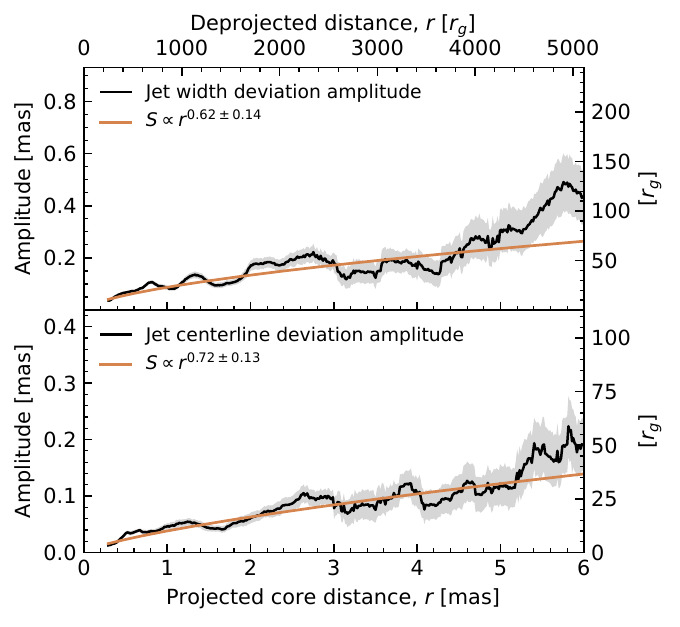}
        \caption{Growth of the width (top) and centerline (bottom) deviation amplitudes with distance: 68\,\% Monte
        Carlo containment of $|\delta Q|$ (black line, $\pm1\sigma$ band) and the normalisation envelope
        $S_Q=a+k\,r^{p}$ (orange), fitted over 0.3--6\,mas.}
        \label{fig:normalisation}
    \end{subfigure}
    \caption{Jet width profile and displacement amplitude normalisation.}
    \label{fig:jet_width_normalisation}
\end{figure*}

For all epochs we use the ridgeline positions of the northern (N) and
southern (S) limbs at projected core distances $0.3\le r\le 3.0$\,mas (185 radii). The time-averaged width profile
is shown in Fig.~\ref{fig:width_profile}.

A reference jet axis is defined as the straight line through the core that best fits, in the least-squares
(perpendicular-distance) sense, the epoch-averaged midpoints of the paired ridgelines. It makes an angle of
$15.8^\circ$ with the image $x$ (right ascension) axis. The transverse offset of a limb at polar angle $\theta$ is
$X=r\sin(\theta-\alpha_{\rm jet})$. From these offsets we form the jet width and centerline,
\begin{equation}
  W(r,t)=X_{\rm N}(r, t)-X_{\rm S}(r, t),\qquad C(r,t)=\frac12\,(X_{\rm N}(r, t)+X_{\rm S}(r, t)),
\end{equation}
and propagate the two limb uncertainties independently. At each radius we subtract the unweighted temporal mean,
which gives the displacements $\delta W$ and $\delta C$.

Because the temporal mean is removed at every radius, a static bend of the jet does not enter the displacements.
The fixed axis only couples width and centerline motions, at a level of $\sin\epsilon\,\tan(\Delta\theta/2)$
(a few per cent), where $\epsilon$ is the local misalignment between axis and jet and $\Delta\theta$ the opening
angle.

The displacement amplitude grows with distance (Figure~\ref{fig:normalisation}). To give all radii comparable weight,
each quantity $Q\in\{W,C\}$ is divided by a fixed envelope, $q_Q=\delta Q/S_Q(r)$. To derive the envelope we draw
1000 Monte Carlo realisations of the measurements within their uncertainties. At each radius we take the 68.27th
percentile of $|\delta Q|$ over the epochs, and we fit $S_Q(r)=a+k\,r^{p}$ to the median of these amplitudes by
generalised least squares. The fit uses errors correlated between radii over 15 pixels and includes all radii out to
6\,mas. We obtain $S_W\simeq0.087\,r^{0.62±0.14}$\,mas and $S_C\simeq0.038\,r^{0.72±0.13}$\,mas. The
normalisation is held fixed in the fits.

\subsection{Wave model and fitting}
\label{app:wave_model}

Width and centerline are fitted independently with a travelling wave,
\begin{equation}
\begin{aligned}
q(r,t) &= A\cos\!\left[\psi(r)-\omega(t-t_0)+\phi_0\right]+B,\\
\psi(r) &= 2\pi\int_{1\,{\rm mas}}^{r}\frac{{\rm d}x}{\lambda(x)},\\
\lambda(r) &= \lambda_0\left(\frac{r}{1\,{\rm mas}}\right)^{\alpha}.
\end{aligned}
\label{eq:wave}
\end{equation}
with $t_0={\rm MJD}\,54127$ (the first epoch). Here $\lambda(r)$ is the local wavelength, and $\phi_0$ is the wave
phase at $r=1$\,mas and $t=t_0$, which lies inside the data. The period is $P=2\pi/\omega$. The pattern speed is
$v_{\rm ph}=\omega\lambda(r)/2\pi$, converted with $1\,{\rm mas\,yr^{-1}}\simeq0.264\,c$ (16.7\,Mpc).

The likelihood is Gaussian with variance $\sigma_q^2+s^2$, where $s$ is a fitted excess scatter. Ridgeline errors are
correlated over $\sim$15 pixels along the jet, so the log-likelihood is divided by $f=15$; this corresponds to an
effective number of independent points $N/15$, describing typical correlation length on the image $l_{\rm corr}\sim f\Delta x_{\rm px} \sim 0.2\,{\rm mas}$. The priors are listed in Table~\ref{tab:wc}.

The posterior is sampled with \texttt{emcee}\footnote{\url{https://emcee.readthedocs.io/}} \citep{ForemanMackey2013}.: 64 walkers and 15\,000 steps, with 5000 steps of burn-in and thinning
by 2 ($3.2\times10^5$ samples per quantity). The walkers start around the maximum a posteriori solution, which was
found by a multi-start optimisation over a grid in ($\lambda_0,\alpha,\omega,\phi_0$); only one optimum was found.
All chains pass our convergence checks. The autocorrelation time is $\le84$ steps, more than $50\,\tau$ steps are
retained, and the median shift between the two chain halves is $<0.1\sigma$.

The results are listed in Table~\ref{tab:wc}. At the first epoch, the phases at 1\,mas are $\phi_0=2.25\pm0.16$\,rad for the width and $-3.09\pm0.16$\,rad for the centerline. The two temporal frequencies agree ($\Delta\omega=-0.0001^{+0.0007}_{-0.0008}$\,rad\,d$^{-1}$), so at a given radius the phase relation between the disturbances is stable over the campaign. Because their wavelengths differ, the phase difference changes along the jet. At the innermost radii the centerline leads the width by $\Delta\phi=2.5\pm0.5$\,rad at 0.3\,mas and $2.2\pm0.3$\,rad at 0.5\,mas. That lies between quadrature and antiphase; since the sign of $\delta C$ is a convention, only $\Delta\phi$ modulo $\pi$ is physically meaningful.

\begin{table*}
  \centering
            \renewcommand{\arraystretch}{1.2}
  
  \caption{Priors and posterior estimates of the wave model (Eq.~\ref{eq:wave}) for jet width and centerline,
  $r\le3$\,mas. Posterior values are medians with 16th/84th percentiles. $\hat A$ is half the 10--90\,\% range of
  the normalised data and $\bar\sigma_q$ its mean uncertainty. $\mathcal N(\mu,\sigma)$ denotes a normal
  distribution with mean $\mu$ and standard deviation $\sigma$, restricted to the range given. $\phi_0$ is
  uniform because $A\cos\phi_0$ and $A\sin\phi_0$ are sampled. Derived quantities (below the gap) are computed from
  the posterior samples.}
  \label{tab:wc}
  \begin{tabular}{llll}
        \hline
\hline
Parameter & Prior & Width & centerline \\
\hline
$A$ & $\mathcal{N}(\hat A, \hat A/2)$ & $0.97 \pm 0.06$ & $0.90 \pm 0.07$ \\
$\lambda_0$ [mas] & $\mathcal{N}(1.5, 1)$; $\lambda_0>0.05$ & $1.38 \pm 0.03$ & $3.00^{+0.19}_{-0.18}$ \\
$\alpha$ & $\mathcal{N}(0.5, 0.5)$; $-1<\alpha<2.5$ & $0.59 \pm 0.07$ & $1.14 \pm 0.19$ \\
$\omega$ [rad d$^{-1}$] & $\mathcal{N}(0.02, 0.05)$; $\omega>0$ & $0.0162 \pm 0.0005$ & $0.0161 \pm 0.0006$ \\
$\phi_0$ [rad] & uniform on $[-\pi, \pi)$ & $2.25 \pm 0.16$ & $-3.09 \pm 0.16$ \\
$B$ & $\mathcal{N}(0, 0.05\hat A)$ & $-0.02 \pm 0.03$ & $0.07 \pm 0.04$ \\
$s$ & $\ln s\sim\mathcal{N}(\ln\bar\sigma_q, 2)$ & $0.60 \pm 0.03$ & $0.75 \pm 0.04$ \\
\\
$P$ [d] & \dots & $388^{+12}_{-11}$ & $390^{+15}_{-13}$ \\
$\lambda(3\,{\rm mas})$ [mas] & \dots & $2.65^{+0.17}_{-0.16}$ & $10 \pm 2$ \\
$\beta_{\rm app}(0.3\,{\rm mas})$ & \dots & $0.168^{+0.018}_{-0.016}$ & $0.19^{+0.06}_{-0.04}$ \\
$\beta_{\rm app}(3\,{\rm mas})$ & \dots & $0.66^{+0.05}_{-0.04}$ & $2.6^{+0.6}_{-0.5}$ \\
\hline
\end{tabular}
\end{table*}

The wave description is consistent over more than one cycle. Each radius samples a different phase of the wave, so in the phase-aligned frame the data span 2.8 periods for the width and 1.9 periods for the centerline, although the campaign covers about one period. The fitted waves follow the data over this whole range (Fig.~\ref{fig:limbs_displ}). The periods are therefore constrained by the coherent space--time pattern, not only by the length of the observing window.

Models are compared by their maximised likelihoods (tempered by $f$) using AIC and BIC with $n_{\rm eff}=N/15$.
A wavelength that grows with distance is strongly preferred over a constant one, with $\Delta{\rm AIC}=76$ and $\Delta{\rm BIC}=67$ for width and centerline combined. The functional form of $\lambda(r)$, however, is not constrained: power-law and linear laws, in both phase conventions, agree within $\Delta{\rm AIC}\le2$. The robust quantities are therefore the growth of $\lambda$, the periods and the pattern speeds at intermediate radii. Extending the fit to 6\,mas requires an independent wave beyond $\sim$3\,mas with a different period ($\Delta{\rm AIC}\approx30$--70 relative to a single wave), so we restrict the analysis to $r\le3$\,mas.

For the centerline, the local wavelength at $r\gtrsim2$\,mas exceeds the fitted range, so $\alpha$ and the outer
pattern speed are only weakly constrained. A single wave leaves localised, time-variable residuals, which are absorbed
by the excess scatter $s\approx0.6$--0.75. The tempering factor and the fixed normalisation are approximations.

\subsection{Separate limb displacements modelling}
\label{app:limbs}

As a technical comparison we apply the same model (Eq.~\ref{eq:wave}) to the transverse displacement of each limb, with each limb normalised by its own envelope. The two limbs give different waves. For the northern limb, $P=396^{+18}_{-17}$\,d, $\lambda(3\,{\rm mas})=3.0^{+0.6}_{-0.5}$\,mas and $\alpha=0.50\pm0.20$. For the southern limb, $P=374^{+17}_{-16}$\,d, $\lambda(3\,{\rm mas})=2.3\pm0.2$\,mas and $\alpha=0.57\pm0.09$.

A common wave in both limbs, with shared spatial and temporal frequencies, is rejected. The likelihood-ratio test gives $p\simeq1\times10^{-12}$, and every joint variant is disfavoured by $\Delta{\rm AIC}\ge56$. Sharing only the temporal frequency is acceptable ($p=0.93$), but the limbs require different wavelengths.

Treating the limbs as independent structures would therefore leave unexplained why one disturbance loses coherence between the two edges of the same jet. The limbs are not separate physical objects but the brightened edges of one flow:
\begin{equation}
  X_{\rm N}=C+W/2,\qquad X_{\rm S}=C-W/2 .
\end{equation}
Each limb therefore records a superposition of the width and centerline modes, which have different wavelengths and pattern speeds. A single wave fitted to one limb returns an effective wavelength that differs between the limbs.

The decomposition is also favoured by the data. Both decompositions were refitted by maximum likelihood to the
same per-limb transverse offsets, with the same noise model and the same number of parameters. Width plus
centerline is then preferred over two independent limb waves by $\Delta{\rm AIC}=112$.

\subsection{Comparison with model-independent fitting}
\label{app:lomb_scargle}

\begin{figure*}
\centering
\begin{minipage}[t]{0.48\textwidth}
  \centering
  \includegraphics[width=\linewidth]{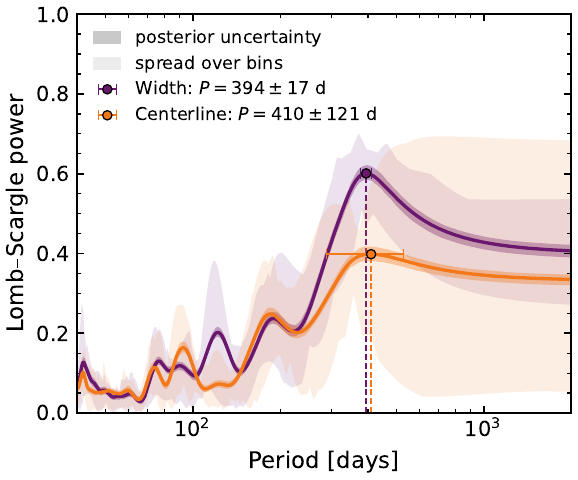}\\
  (a)
\end{minipage}\hfill
\begin{minipage}[t]{0.48\textwidth}
  \centering
  \includegraphics[width=\linewidth]{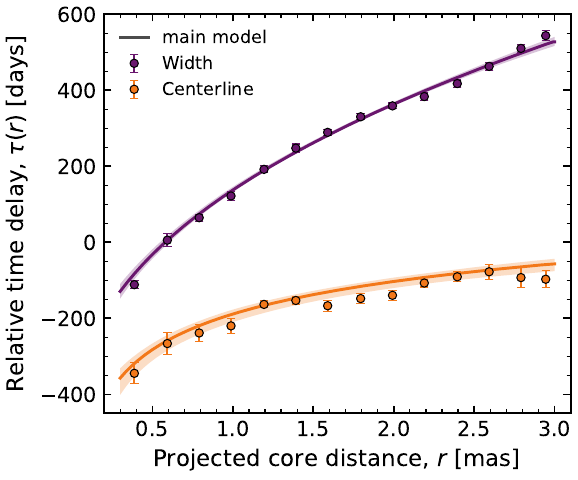}\\
  (b)
\end{minipage}
\caption{Model-independent check of the width and centerline waves.
(a) Generalised Lomb--Scargle periodograms of the normalised displacements in 0.2\,mas bins ($r\le3$\,mas), averaged over the bins.
Dark bands: posterior uncertainty; light bands: spread over the bins.
Markers mark the averaged peaks; error bars are leave-one-epoch-out jackknife uncertainties.
(b) Relative time delay of the wave maximum, $\tau(r)=\phi(r)/\omega$, measured per bin at the Lomb--Scargle period.
Lines and bands: the main model (Table~\ref{tab:wc}) and its uncertainty.}
\label{fig:lomb_scargle}
\end{figure*}

As an independent check of the wave model (Eq.~\ref{eq:wave}), which does not assume any form of $\lambda(r)$, we estimated the temporal periods and the delays along the jet directly from the data. The normalised width and centerline displacements at $r\le3$\,mas were averaged in 0.2\,mas bins ($\approx$ the correlation length of the ridgelines), and for each bin we computed the generalised Lomb--Scargle periodogram with a floating mean and measurement uncertainties \citep{Lomb1976, Scargle1982, Zechmeister2009, VanderPlas2018}. The periodograms were averaged over the bins (Fig.~\ref{fig:lomb_scargle}a). Their uncertainty was estimated from 200 realisations of the data drawn within the posterior uncertainties, and the uncertainty of the peak period from a leave-one-epoch-out jackknife \citep{Efron1981}. The averaged periodograms peak at $P = 394 \pm 17$\,d for the width and $410 \pm 121$\,d for the centerline,, consistent with the periods of the wave fit (Table~\ref{tab:wc}). The centerline peak is broad because the period is close to the 434\,d time span of the data.

At each bin we then fitted a sinusoid with the Lomb--Scargle period by weighted least squares, scaling the parameter covariance by the reduced $\chi^2$, and converted its phase into the time delay of the wave maximum, $\tau(r) = \phi(r)/\omega$ (Fig.~\ref{fig:lomb_scargle}b). The delays increase monotonically with distance following the main model within uncertainties. The model-independent delays thus reproduce both the different propagation of the two disturbances and the curvature of $\tau(r)$ that indicates their acceleration.

\section{Structure of brightened patterns inside the jet}
    \label{app:bright_patterns}
    \subsection{Flux bridge detection and significance}
        \label{app:bridge}

\begin{figure*}
          \centering
          \includegraphics[width=1.0\textwidth]{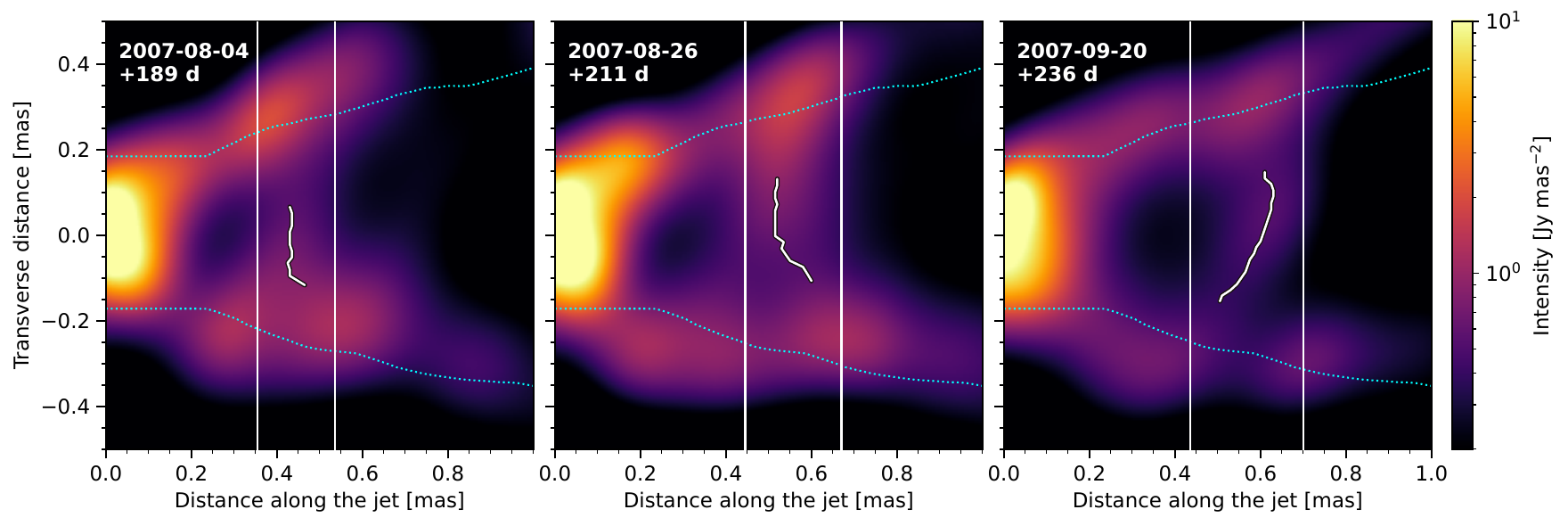}
          \caption{Inner jet (jet axis is aligned with horizontal axis, north up) on 2007 August 4, August 26 and September 20. The
          white line marks the ridge of the flux bridge where its signal-to-noise ratio is $\geq2$ and it lies at least 0.08\,mas
          inside the limbs of that epoch; vertical white lines bracket the flux bridge; dotted lines show the epoch-averaged limbs.}
          \label{fig:bridge_epochs}
        \end{figure*}

        Within $\sim$0.7\,mas of the core, the images of 2007 August 4, August 26 and September 20 show a bright flux band (a flux "bridge"), a feature connecting two brightened limbs of the jet (Fig.~\ref{fig:bridge_epochs}). We studied the motion of this distinct feature.
        
        We did all measurements in a frame aligned with the jet axis (the same axis as in Appendix~\ref{app:modelling}), with $s$ the distance along the jet and $t$ the transverse offset. The position of the flux bridge in each epoch is the first maximum, of the brightness averaged over the central part of the jet, $|t-t_{\rm c}(s)|<0.35\,h(s)$, where $t_{\rm c}$ and $h$ are the centre and half-width of the epoch-averaged limbs. Its uncertainty is defined by the scatter of the same measurement over the 40 MGVI posterior samples of the epoch. A weighted linear fit to the three positions gives velocity of $1.14\pm0.17$\,mas\,yr$^{-1}$, i.e. $\beta_{\rm app}=0.30\pm0.04$.
        
        To test whether the flux bridge extends across the jet, we use the transverse coordinate $u=(t-t_{\rm c})/h$, which equals $\mp1$ on the southern and northern limbs. A window of width $\Delta u=0.15$ is moved across the jet in steps of one image pixel (0.0146\,mas). In each window the brightness profile along the jet is formed, its maximum within $\pm0.1$\,mas of the flux bridge position is located, and its contrast is measured against the mean of the profile 0.15\,mas before and after the maximum. The signal-to-noise ratio is the mean contrast divided by its standard deviation over the posterior samples.
        
\begin{figure*}
          \centering
          \includegraphics[width=\textwidth]{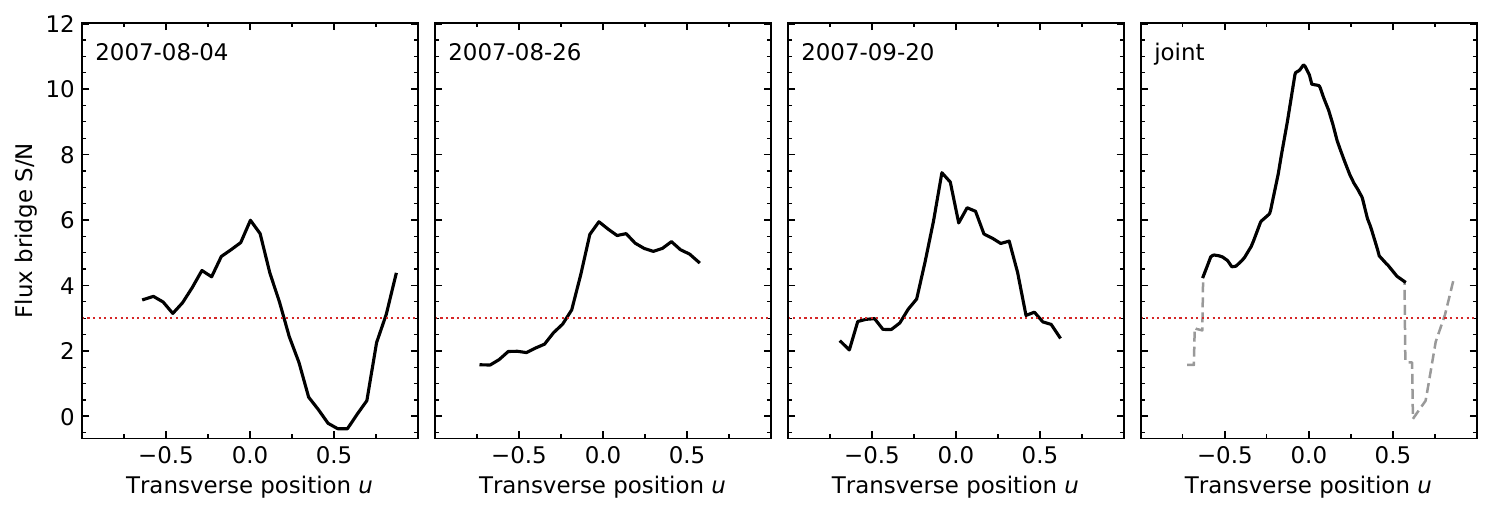}
          \caption{Significance of the flux bridge across the jet. Left three panels: S/N of the flux bridge in a window moving from the
          southern ($u=-1$) to the northern ($u=+1$) limb, restricted to the limbs of each epoch. Right: joint significance
          $Z=\sum{\rm S/N}/\sqrt{n}$; the dashed part is covered by fewer than three epochs. The dotted line marks S/N $=3$.}
          \label{fig:bridge_sig}
        \end{figure*}

        Because the limbs move from epoch to epoch, each window is restricted to within 0.9 of the half-width defined by the ridgelines of that epoch, so that no window reaches the actual limbs. The significance profiles are shown in Fig.~\ref{fig:bridge_sig}. The flux bridge has maximum S/N of 3.9, 6.5 and 4.7 in the three epochs, and is weak towards the northern limb on 2007 August 4 and towards the southern limb on August 26. Combining the epochs as $Z=\sum{\rm S/N}/\sqrt{n}$ gives $Z=4.5$--8.0 over $-0.61\le u\le0.61$, the range covered in all three epochs, with the maximum near the jet axis. Adjacent windows are strongly correlated, since the posterior samples are correlated over $\sim$0.15--0.2\,mas, which leaves about two to three independent resolution elements across the jet.
    
    \subsection{Axial brightness contrast and the jet narrowing phase}
        \label{app:axial_contrast}

\begin{figure*}
          \centering
          \includegraphics[width=\textwidth]{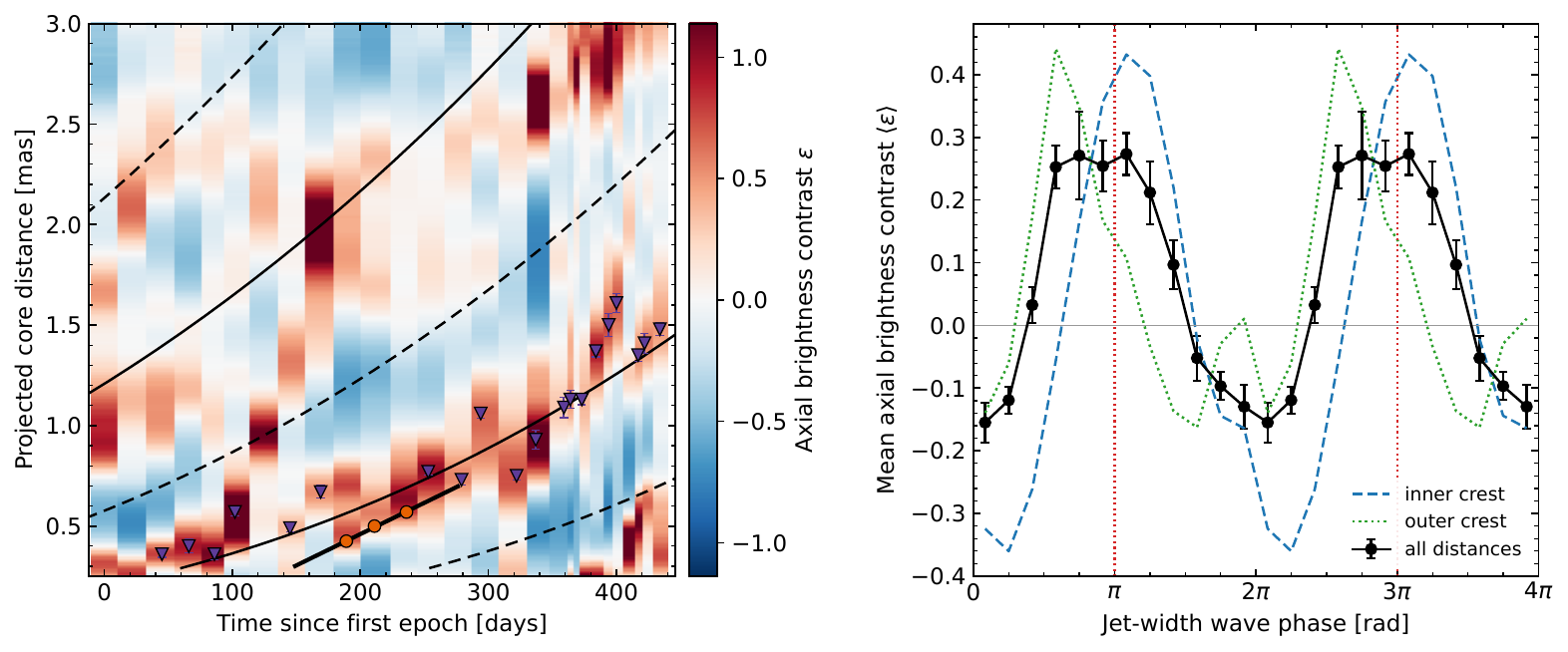}
          \caption{Left panel: axial brightness contrast $\epsilon$ (brightness in the central 5\% of the jet width relative to its campaign mean, normalised per epoch) versus time and distance from the core. Solid (dashed) lines: narrowest (widest) phase of the fitted width wave. Circles: positions of the flux bridge, with their linear fit (thick line). Triangles: positions of local axial brightness enhancements identified independently in individual epochs in the vicinity of the inner jet-width minimum. Right panel: $\epsilon$ folded on the phase of the width wave (shown over two cycles), for all distances and for the inner (carrying the flux bridge) and outer compression crests separately; dotted lines mark the narrowest phase.}
          \label{fig:bridge_excess}
        \end{figure*}

        To investigate a possible connection between the flux bridge and the jet-width disturbance, we examine how the brightness along the jet axis varies with the phase of the width wave. We first measure the brightness $I_{\rm ax}(s,t)$ within the central 5\% of the jet width at each epoch. To isolate local brightness variations, we divide this profile by its mean across all epochs at each distance and then normalise each epoch by its median over 0.25--3\,mas, removing epoch-to-epoch changes in the overall brightness. The resulting relative brightness excess is denoted by $\epsilon(s,t)$ (Fig.~\ref{fig:bridge_excess}, left).

        We then assign each point at $0.29\le s\le3$\,mas a phase of the fitted width wave, $\Phi=\psi(s)-\omega(t-t_0)+\phi_0$, where $\Phi=0$ corresponds to the widest part of the jet and $\Phi=\pi$ to the narrowest. Averaging $\epsilon$ in phase bins reveals how the axial brightness depends on the jet width (Fig.~\ref{fig:bridge_excess}, right; uncertainties are derived from posterior samples). We quantify this dependence using $A_{\rm c}=2\langle\epsilon(-\cos\Phi)\rangle$, which is positive when the jet interior is brighter near the narrowest part of the wave. To assess statistical significance, we randomly shuffle the observing times, preserving spatial correlations along the jet. We obtain $A_{\rm c}=0.222\pm0.028$, exceeding the values from all 2000 permutations ($p<5\times10^{-4}$). The phase-folded profile shows enhanced axial brightness over $\Phi\simeq1.8$--3.4\,rad, around the narrowest part of the jet.
        
        This enhancement is present at both jet-width minima covered by the monitoring. For the inner minimum, associated with the flux bridge, we find $A_{\rm c}=0.34$, with peak brightness just after the narrowest point ($\Phi\simeq3.4$\,rad). For the outer minimum, $A_{\rm c}=0.14$, with the peak just before it ($\Phi\simeq1.8$\,rad). The tracked flux bridge itself occupies $\Phi=2.2$--2.4\,rad. In contrast, folding the same brightness data on the phase of the centerline wave reveals no significant positive association ($A_{\rm c}=-0.071\pm0.013$, $p=0.99$).
        
        To complement the analysis of the temporal brightness excess, we examine local brightness enhancements along the jet axis in individual epochs. Unlike the analysis above, these features are identified based on their brightness contrast relative to the surrounding emission within the same epoch, without reference to the campaign-averaged brightness distribution. Their positions can therefore be compared directly with the propagation of the jet-width minima. We find that local brightness enhancements are preferentially located in the vicinity of the apparent jet narrowing and approximately follow its downstream evolution. This suggests that the flux bridge identified in Sect.~\ref{sec:bright_patterns} is not an isolated feature, but a particularly pronounced manifestation of a more persistent brightness pattern associated with the width disturbance. This motivates the analysis in Appendix~\ref{app:helix_fit}, where we examine the spatial coherence of this pattern across the jet interior.
        
    \subsection{Fast moving pattern}
        \label{app:fast_feature}

\begin{figure}
          \centering
          \includegraphics[width=\hsize]{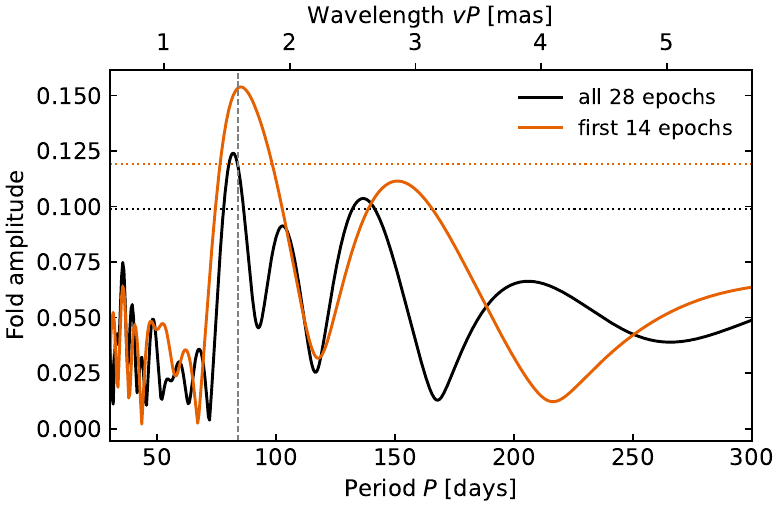}
          \caption{Amplitude of the contrast folded at the speed of the fast feature versus period, for all epochs (black) and the first 14 epochs (orange). Dotted lines: 95\% level of the maximum over the period from permutations of the epoch times. Dashed line: the adopted $P=84$\,d.}
          \label{fig:fast_fold}
        \end{figure}

    Between 2007 May and July (days 102--169), the axial brightness contrast, apart from pattern connected to the flux bridge, shows a bright feature that moves much faster than the width wave (Fig.~\ref{fig:fast_map}). Its positions in four epochs are the maxima of $\epsilon$ found as in Appendix~\ref{app:axial_contrast}. A weighted linear fit gives apparent speed estimate of $6.91\pm0.61$\,mas\,yr$^{-1}$, i.e. $\beta_{\rm app}=1.82\pm0.16$. Error there is determined by the scatter of the positions relative to linear fit. To test whether the feature recurs, we fold the contrast maps $\epsilon(s,u)$ of Appendix~\ref{app:helix_fit}, averaged over $-1.0\le u\le-0.5$, at this speed and compute the amplitude of the best sinusoid as a function of the period (Fig.~\ref{fig:fast_fold}). The amplitude peaks at 82\,d for all 28 epochs and at 85\,d for the first 14 epochs. Shuffling the observing times gives $p=0.003$ and 0.002, including the search over the period. As an assumed period estimate we adopt $P=84$\,d, which for the estimated pattern speed gives a wavelength of 1.59\,mas.

        \begin{figure}
          \centering
          \includegraphics[width=\hsize]{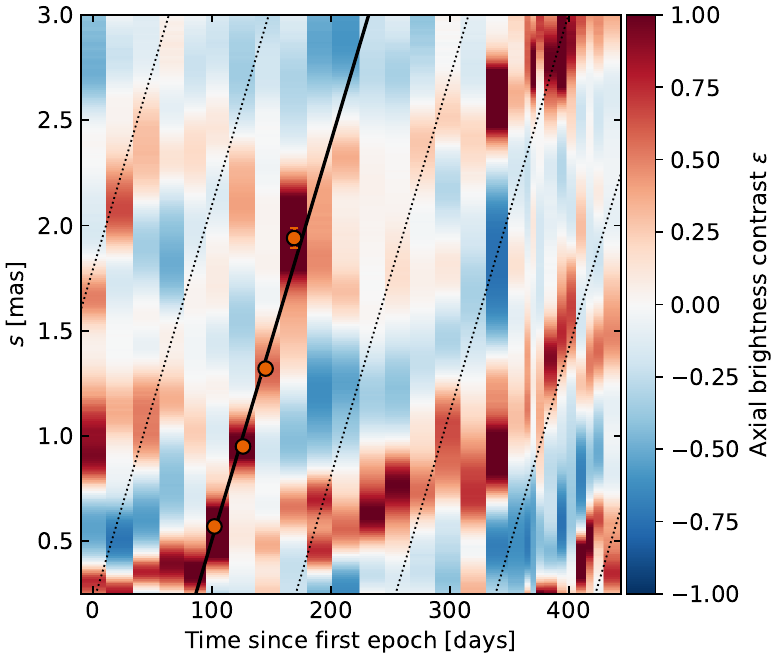}
          \caption{Axial brightness contrast $\epsilon$ versus time and distance along the jet. Orange: maxima of the fast feature. Solid line: linear fit ($6.91$\,mas\,yr$^{-1}$). Dotted lines: the same track shifted by multiples of the wavelength for $P=84$\,d.}
          \label{fig:fast_map}
        \end{figure}

        \subsection{Helical brightness patterns}
        \label{app:helix_fit}

        In Appendix~\ref{app:axial_contrast}, we show that axial brightness enhancements are associated not only with the flux bridge but more generally with the apparent jet narrowing. We now examine whether these enhancements form a spatially coherent pattern across the jet interior. In the configuration illustrated in Fig.~\ref{fig:jet_schematic}, the flux bridge (Appendix~\ref{app:bridge}) corresponds to a segment of a rotating magnetic flux tube near its first projected loop. If this interpretation is correct, the emission between the limbs should preferentially follow the projected trajectory of the flux tube across different epochs and extend beyond the region where the flux bridge is directly identified. We test this hypothesis for the two brightness patterns identified in Sect.~\ref{sec:bright_patterns}. For the slow pattern, we adopt the period and propagation speed of the width wave (Table~\ref{tab:wave_parameters}). For the fast pattern, we adopt an apparent speed of $6.91\pm0.61$\,mas\,yr$^{-1}$ ($\beta_\mathrm{app}=1.82\pm0.16$), obtained from a linear fit to its positions in four epochs, and a period of 84\,d, estimated by phase-folding the brightness contrast at this propagation speed.
        
        We use the coordinates of Appendix~\ref{app:bridge}, with $t_c$ and $h$ taken from the fitted limb positions (width and centerline models combined) of each epoch, so the limbs lie at $u=\pm1$. The axial brightness contrast of Appendix~\ref{app:axial_contrast} is extended to the whole jet, $\epsilon(s,u)$, with its uncertainty $\sigma_\epsilon$ from the posterior samples. The template is the helix of Fig.~\ref{fig:jet_schematic}: it rotates rigidly with the period of the pattern, moves with its speed, and is projected at $\theta=17^\circ$ including light-travel delays. Its radius is a fixed fraction $\kappa$ of the local jet radius. Period and speed are fixed. We fit $\kappa$, the phase of the helix and the sense of rotation, jointly to all 28 epochs for the slow pattern and to the eight epochs between days 80 and 240 for the fast one. The score is
        \begin{equation}
          \mathrm{S/N}=\frac{\sum_{i}\sum_{k}\epsilon_i(s_k,u_k)}{\left[\sum_{i}\sum_{k}\sigma_{\epsilon,i}^2(s_k,u_k)\right]^{1/2}},
        \end{equation}
        where $i$ is the epochs number and $k$ is the radial point number for points spaced by 0.01\,mas along the template. To test significance, we shuffle observing epochs and the fitting procedure is repeated, $10^4$ times. This keeps static structure, such as limb brightening, but removes the motion. The chance level is the 95th percentile of these fits, and uncertainties come from 1000 bootstrap resamples of the epochs.
        
\begin{figure}
          \centering
          \includegraphics[width=\hsize]{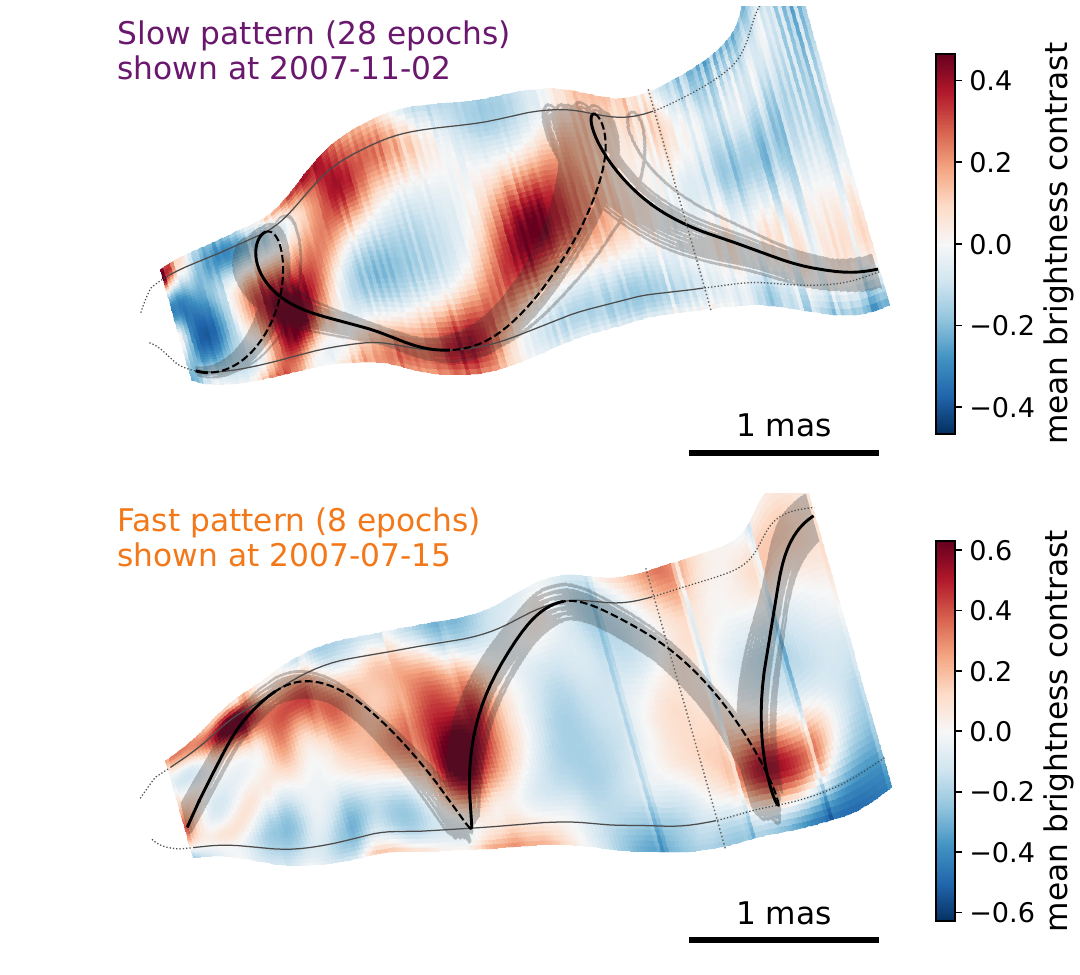}
          \caption{Brightness contrast stacked in the frame co-moving with each pattern and shown on the sky at a reference epoch. Top panel shows the slow pattern at 2007 November 2; bottom panel shows fast pattern at 2007 July 15. Black line demonstrates fitted helix (solid: near side, dashed: far side). Grey line demonstrates 68\% range of the bootstrap fits. Thin lines show model limbs, dotted line show their extrapolated positions.}
          \label{fig:helix_stack}
        \end{figure}

        The slow pattern reaches ${\rm S/N}\,=\,82.3$, against a chance level of 67.0 ($p=5\times10^{-4}$), with $\kappa=1.00$ (0.95--1.20). The fast pattern reaches S/N\,=\,56.6, against 45.4 ($p=7\times10^{-4}$), also with $\kappa=1.00$ (0.95--1.20). Both helices therefore run close to the limbs. The stacked contrast maps, co-moving with each pattern, show the brightness concentrated along the fitted tracks (Fig.~\ref{fig:helix_stack}).
        
        Based on ${\rm S/N}$ comparison, the direction of rotation is clear only for the fast pattern. It rotates clockwise in cross-section in 98\% of the bootstrap resamples. For the slow pattern both senses give similar scores (82.3 for counter-clockwise and 83.8 for clockwise), and their difference is not significant. However, only the counter-clockwise helix follows the whole bright pattern, including the band that crosses the jet beyond 1.8\,mas. The clockwise helix follows the brightening along the northern limb inside 1.6\,mas and misses the pattern further out. We therefore adopt counter-clockwise rotation for the slow pattern, as in Fig.~\ref{fig:jet_schematic}, as the preferred one based on the morphology. The two patterns would then rotate in opposite directions.

\section{Anchoring of the fast flux tube in the plunging region}
\label{app:fast_footpoint}

Assuming that the fast helical pattern traces a magnetic flux tube corotating with its footpoint, we estimate its possible anchoring location in a retrograde accretion flow. Close to a rotating black hole, relativistic frame dragging forces the plunging material to reverse its direction of rotation relative to a distant observer. In geometrised units ($G=M_{\rm BH}=c=1$), the angular velocity of equatorial material in the Kerr metric is given by \citep{Bardeen1972}
\begin{equation}
    \Omega(r)=\frac{2a_*+\ell(r-2)}{r^3+a_*^2(r+2)-2a_*\ell},
    \label{eq:plunging_omega}
\end{equation}
where $a_*$ is the dimensionless black hole spin and $\ell=-u_\phi/u_t$ is the specific angular momentum per unit energy. For a retrograde flow ($\ell<0$ and $a_*>0$), the angular velocity changes sign at
\begin{equation}
    r_0=2+\frac{2a_*}{|\ell|}.
    \label{eq:rotation_reversal}
\end{equation}
Inside this radius, the material rotates in the direction of the black hole spin, despite retaining negative angular momentum.

For $a_*=0.9$, the retrograde innermost stable circular orbit (ISCO) is located at $r_{\rm ISCO}\simeq8.7\,r_g$. To account approximately for possible angular momentum loss in the accretion flow, we consider values of $|\ell|$ between 40\% and 100\% of its value at the retrograde ISCO. Equation~\ref{eq:rotation_reversal} then gives $r_0\simeq2.4$--$3.0\,r_g$. The rotation period measured by a distant observer is
\begin{equation}
    P(r)=\frac{2\pi t_g}{|\Omega(r)|},
    \label{eq:plunging_period}
\end{equation}
where $t_g=GM_{\rm BH}/c^3$. For the adopted black hole mass of $6.6\times10^9\,M_\odot$, the observed period of 84\,d is reproduced at $r\simeq2.3$--$2.6\,r_g$ on the corotating side of the transition.

For comparison, the angular velocity of the black hole horizon is
\begin{equation}
    \Omega_{\rm H}=\frac{a_*}{2(1+\sqrt{1-a_*^2})}.
\end{equation}
Assuming the characteristic field-line angular velocity $\Omega_{\rm F}\simeq\Omega_{\rm H}/2$ \citep{Blandford1977}, a horizon-threading magnetic flux tube would have a rotation period of approximately 15\,d, considerably shorter than that of the fast pattern.

    The inferred rotation direction and period of the fast pattern are thus consistent with a flux tube anchored in the plunging region, close to the radius where the gas changes its direction of rotation. The estimated radius is uncertain, as magnetic stresses can redistribute angular momentum inside the ISCO, particularly in MAD flows. The strong differential rotation in this region may also explain why the fast pattern is observed only over a short time interval.

\section{Flux bundle pitch angle estimation}
    
    The propagation speed of a disturbance associated with a rotating helical magnetic flux tube can be used to constrain the relative strengths of the poloidal and toroidal magnetic field components. The local geometry of a helical magnetic field line is described by
    \begin{equation}
        \frac{\mathrm{d}\phi}{\mathrm{d}z} = \frac{1}{R_{\rm j}}\frac{B_{\phi}}{B_z},
        \label{eq:magnetic_helix}
    \end{equation}
    where $R_{\rm j}$ is the local jet radius, and $B_z$ and $B_{\phi}$ are the axial and toroidal magnetic field components, respectively.
    
    Assuming that the magnetic flux tube rotates with an angular frequency $\Omega = 2\pi/P$, its rotation produces a disturbance propagating along the jet axis with an intrinsic phase speed
    \begin{equation}
        \beta_{\rm in} = \frac{\Omega}{c}\left|\frac{\mathrm{d}\phi}{\mathrm{d}z}\right|^{-1} = \frac{2\pi R_{\rm j}}{cP}\left|\frac{B_z}{B_{\phi}}\right|.
        \label{eq:magnetic_phase_speed}
    \end{equation}
    The intrinsic phase speed is related to the observed apparent propagation speed through
    \begin{equation}
        \beta_{\rm in} = \frac{\beta_{\rm app}}{\sin \theta + \beta_{\rm app}\cos \theta},
    \end{equation}
    where $\theta$ is the jet viewing angle. Rearranging Eq.~\ref{eq:magnetic_phase_speed}, we obtain the ratio of the axial and toroidal magnetic field components:
    \begin{equation}
        \left|\frac{B_z}{B_{\phi}}\right| = \frac{\beta_{\rm in}}{2\pi}\frac{cP}{R_{\rm j}} = \frac{\beta_{\rm in}}{2\pi}\frac{P/t_{\rm g}}{R_{\rm j}/r_{\rm g}},
        \label{eq:magnetic_field_ratio}
    \end{equation}
    where $r_{\rm g}=GM_{\rm BH}/c^2$ is the gravitational radius and $t_{\rm g}=r_{\rm g}/c$ is the corresponding gravitational timescale.
    
    Adopting a rotation period of $P=388\,\mathrm{d}\simeq1031\,t_{\rm g}$, a local jet radius at the position of flux bridge ($\sim 0.5$\,mas) of $R_{\rm j}=70.6\,r_{\rm g}$, and an intrinsic propagation speed of $\beta_{\rm in}\simeq0.43$--$0.47$ there, we obtain
    \begin{equation}
        \left|\frac{B_z}{B_{\phi}}\right| \simeq 1.00\text{--}1.08.
    \end{equation}
    The corresponding magnetic pitch angle, defined with respect to the jet axis, is
    \begin{equation}
        \psi_B = \arctan\left|\frac{B_{\phi}}{B_z}\right| \simeq 43^{\circ}\text{--}45^{\circ}.
    \end{equation}
    This suggests a helical magnetic field configuration with approximately equal contributions from the axial and toroidal magnetic field components. Within the framework of the proposed rotating magnetic flux tube model, neither component strongly dominates the local magnetic field structure.

    In the relativistic force-free jet configuration considered by \citet{Tchekhovskoy2008}, the toroidal magnetic field approximately balances the rotation-induced electric field, $|B_\phi|\simeq E=(\Omega R_{\rm j}/c)B_p$. Assuming $B_p\simeq B_z$, this yields
    \begin{equation}
        \left|\frac{B_z}{B_{\phi}}\right|_{\rm ff}
        \simeq \frac{1}{2\pi}\frac{cP}{R_{\rm j}} \simeq 2.32,
        \label{eq:magnetic_field_ratio_ff}
    \end{equation}
    with the corresponding magnetic pitch angle
    \begin{equation}
        \psi_{B,\rm ff} \simeq 23^{\circ}.
    \end{equation}
    The additional factor of $\beta_{\rm in}$ in Eq.~\ref{eq:magnetic_field_ratio} results in a larger magnetic pitch angle ($\sim45^{\circ}$), implying a more tightly wound magnetic field configuration with a relatively stronger toroidal component. This difference reflects finite plasma inertia in the disk-anchored magnetic flux tube and possibly some deviations from the adopted force-free field geometry.
    
    For the fast pattern ($P=84$\,d $\simeq223\,t_{\rm g}$, $\beta_{\rm in}\simeq0.90$; Appendix~\ref{app:helix_fit}), Eq.~\ref{eq:magnetic_field_ratio} gives $|B_z/B_\phi|\simeq0.45$ at 0.5\,mas and 0.24 at 3\,mas ($\psi_B\simeq66^\circ$--$76^\circ$), i.e. a strongly toroidal field. Since $\beta_{\rm in}$ is close to unity, these values are close to the force-free ones ($\psi_{B,\rm ff}\simeq63^\circ$--$75^\circ$), but they rely on the stronger assumption that the fast pattern also traces a field line at the jet radius.

\end{appendix}

\end{document}